\PassOptionsToPackage{hyperfootnotes=false}{hyperref}
\documentclass[fleqn,usenatbib]{mnras}

\usepackage{newtxtext,newtxmath,multirow}

\usepackage[T1]{fontenc}

\DeclareRobustCommand{\VAN}[3]{#2}
\let\VANthebibliography\thebibliography
\def\thebibliography{\DeclareRobustCommand{\VAN}[3]{##3}\VANthebibliography}

\usepackage{graphicx}	
\usepackage{amsmath}	
\hypersetup{hypertexnames=false}

\title[Cosmology with multiple radial windows]{Cosmological Constraints from Two-Point Clustering Statistics with Multiple Radial Binning Windows}

\author[J. Li et al.]{
Jiawei Li$^{1}$, Xin Sun$^{1}$, Xu Xiao$^{1}$,
Longlong Feng$^{1,2}$\thanks{E-mail: flonglong@mail.sysu.edu.cn}, Tengpeng Xu$^{1,2}$, Xiao-Dong Li$^{1,2}$, 
Weishan Zhu$^{1,2}$, 
\newauthor
Zhao Chen$^{3,4,5}$ and Yu Yu$^{3,4,5}$
\\
$^{1}$School of Physics and Astronomy, Sun Yat-sen University, 2 Daxue Road, Tangjia, Zhuhai, 519082, China \\
$^{2}${CSST Science Center for the Guangdong–Hong Kong–Macau Greater Bay Area, SYSU, Zhuhai, China} \\
$^{3}${Department of Astronomy, School of Physics and Astronomy, Shanghai Jiao Tong University, Shanghai 200240, China}\\
$^{4}${State Key Laboratory of Dark Matter Physics, School of Physics and Astronomy, Shanghai Jiao Tong University, Shanghai 200240, China}\\
$^{5}${Key Laboratory for Particle Astrophysics and Cosmology (MOE)/Shanghai Key Laboratory for Particle Physics and Cosmology, Shanghai 200240, China}
}

\date{}

\begin{document}
\maketitle


\begin{abstract}

For a Gaussian random field, all information accessible to two-point statistics is encoded in the power spectrum; radial windows therefore provide alternative projections rather than new physical content. The late-time galaxy field, however, is a discrete sampling of a non-Gaussian density field shaped by nonlinear evolution, tracer bias, mode coupling, and shot noise. Different windows can consequently exhibit different sensitivities to these effects and to cosmological parameters when measurements are compressed into finite data vectors. Using the \textsc{Hermes} algorithm, we perform a generalized full-shape analysis of the real-space two-point correlation function, treating the radial window as a flexible component of the statistic. We consider a finite-width shell, a quasi-Gaussian window, and a cosine-based window. Their predictions are modelled with Gaussian-process emulators trained on the \textsc{Kun} simulation suite, while mock measurements and covariances are derived from the \textsc{Jiutian} simulation. The three windows have distinct Fourier-space responses and yield appreciably different cosmological constraints. Joint analyses further tighten the constraints after inclusion of the full cross-covariance, showing that the windowed statistics are not fully redundant within the adopted sampling and compression scheme. For a finite catalogue and a limited number of radial measurements, combining multiple windows can extract the available two-point clustering information more effectively. This framework has promising applications to reconstructed real-space clustering in upcoming galaxy surveys, provided that reconstruction uncertainties are adequately controlled.

\end{abstract}




\section{Introduction}

The clustering of large-scale structure is a primary observational probe of
modern cosmology.  The distribution of galaxies, dark-matter haloes, and matter
encodes the expansion history of the Universe, the growth of structure, and the
statistics of primordial density fluctuations
\citep{Peebles1980,Cole2005,Eisenstein2005,Alam2017_BOSS,DESI2024VII_cosmo}.
Two-point statistics, expressed as the correlation function in configuration
space or the power spectrum in Fourier space, provide the standard description
of this clustering and form the basis of a wide range of cosmological analyses
\citep{DavisPeebles1983,kaiser1987,LandySzalay1993,hamilton1993,hamilton1997,Zehavi2011,sanchez2012,Grieb2017,DESI2024V_FS}.

For a statistically homogeneous Gaussian random field, the two-point function
fully specifies the field statistics.  The power spectrum and the unbinned
correlation function are equivalent representations, and a radial window simply
forms a linear projection of the same two-point information.  Consequently, if
the correlation function were measured continuously over the relevant scales
with an exactly known covariance, no deterministic choice or combination of
radial windows could create additional physical information or exceed the
Fisher information of the complete measurement.  This Gaussian limit provides
an important reference for interpreting any apparent gain from multiple
windows.

The observed late-time galaxy distribution differs substantially from this
idealized limit. Nonlinear gravitational evolution couples Fourier modes and
generates non-Gaussian structure, while galaxy bias and discrete sampling add
further scale dependence and shot noise. A windowed two-point statistic does
not convert higher-order information into new independent observables, but its
radial weighting determines how nonlinear features, mode coupling, and noise
enter a finite data vector. Because clustering on different scales responds
differently to cosmological parameters, alternative windows can retain
different parameter sensitivities and produce different covariance structures
and degeneracy directions. Distinct constraints from finite windowed data
vectors are therefore compatible with the fact that the windows themselves do
not create new information.

This question is increasingly relevant as galaxy surveys improve the precision of clustering measurements. The Two-degree Field Galaxy Redshift Survey and the Sloan Digital Sky Survey established the
power spectrum and two-point correlation function as precision probes \citep{norberg2001,hawkins2003,Cole2005,zehavi2005,Tegmark2006}. BOSS and eBOSS subsequently enlarged the available galaxy and quasar samples \citep{dawson2013,reid2016,gil-marin2016,beutler2017,bautista2020,Alam2021_eBOSS}, and DESI now provides substantially greater statistical power for BAO and full-shape analyses \citep{turner2026,findlay2025,DESI2024VI_BAO,DESI2024V_FS}.
In parallel, wide-field photometric surveys, including the Hyper Suprime-Cam Subaru Strategic Program (HSC-SSP), the Dark Energy Survey (DES), and the Kilo-Degree Survey (KiDS), have provided extensive imaging data for angular and projected galaxy-clustering analyses \citep{Aihara2018_HSC,Abbott2018_DES,Kuijken2019_KiDS}. Future and ongoing Stage-IV surveys, including Euclid, the Chinese Space Station Telescope (CSST), the Nancy Grace Roman Space Telescope's High-Latitude Wide-Area Survey (HLWAS), and the Vera C. Rubin Observatory's Legacy Survey of Space and Time (LSST), will further expand the available clustering measurements and place stronger demands on statistical modelling and information compression \citep{collaboration2022,collaboration2020,collaboration2024, Euclid2025Overview,CSST,xiong2025,gong2025,miao2022, Ivezic2019_LSST,sanderson2026near-735}.

In parallel, two-point analyses have evolved from conventional BAO measurements
to anisotropic full-shape inference of parameters such as $\Omega_{\rm m}$,
$H_0$, $\sigma_8$, and the growth rate
\citep{Ivanov2020_BOSSFS,Chen2022_BOSS2pt,Semenaite2022_eBOSSFS,DESI2024VII_cosmo,RamirezSolano2025_ConfigFS}.
A range of extensions modify how the density field is sampled or weighted.  Marked
correlation functions reweight pairs according to their environments, while
density-split clustering conditions the measurement on the large-scale density
field
\citep{Yang2020_MarkedCF,Armijo2024_MarkedCF,Paillas2024_DensitySplit,CuestaLazaro2024_DensitySplit}.
Related work has investigated angular compressions of anisotropic clustering
\citep{Shi2025_CSSTBAO,Xu2025_DensitySplitBAO} and the dependence of one-point
statistics and counts-in-cells on the smoothing kernel
\citep{Uhlemann_Cylinder,Uhlemann_distantSpheres}. Together, these studies show
that the construction of a finite statistic can strongly affect how efficiently
the information in a density field is represented.

Radial windows offer a direct way to explore this freedom within the real-space
two-point function.  Finite-width or smoothly varying windows can suppress
poorly measured combinations of scales and improve numerical stability, whereas
localized, compensated, or oscillatory kernels can emphasize a different
scale-dependent response. The window also defines a natural basis for
compression: a finite collection of filtered measurements replaces a much more
finely sampled correlation function. The relevant question is therefore not
whether a window generates information, but how effectively a chosen set of
windows preserves and organizes the information available to a practical analysis.

The multiresolution framework of \citet{Feng2007_BeylkinCramer} makes this
generalization computationally efficient by expressing radial pair counts as
inner products between the original and window-filtered density fields.
\citet{Yue2024_PairCounting} developed this interpretation for two-point and
higher-order correlation functions, and \citet{Ju2024_InSituMultipole} extended
the in-situ strategy to multipole measurements of the isotropic three-point
correlation function.  Within this framework, the same field representation can
be reused with different radial kernels, so the window becomes a controllable
component of the estimator rather than a fixed binning prescription.

Although the radial-window framework considered in this work focuses on three-dimensional real-space clustering, its underlying weighting strategy could in principle be extended to photometric surveys through angular or projected correlation statistics, with appropriate treatment of photometric redshift uncertainties and projection effects. The \textsc{Hermes} algorithm computes clustering statistics directly from density-field representations and allows flexible weighting through the choice of window functions. This formulation can also be extended to redshift-space clustering by introducing anisotropic, axisymmetric windows defined relative to the line of sight. Developing and validating such redshift-space window statistics is one of the directions of our future work.

In this work, we use the \textsc{Hermes} implementation of this framework to
compare three radial-window statistics \citep{feng2026hermes}: a conventional finite-width spherical
shell, a quasi-Gaussian shell, and a cosine-based window.  Their Fourier-space
responses differ in shape and phase and therefore project different
scale-dependent combinations of the same clustering field.  We model the three
statistics with a common Gaussian-process emulator trained on the \textsc{Kun}
simulation suite and evaluate their individual and joint cosmological
constraints using mock measurements and covariance matrices from the
\textsc{Jiutian} simulation.  Our aim is to quantify how strongly the inferred
constraints depend on the radial window and whether multiple windows provide
non-redundant responses within the adopted finite compression.

Because all windows are deterministic measurements of the same catalogue, a
tighter joint constraint is not, by itself, evidence for irreducible new
information. The improvement may reflect complementary projections, but it may
also benefit from the greater dimension and flexibility of the combined data
vector. A dimension-matched compression, Fisher-information analysis, or an
equivalent comparison of covariance-weighted effective modes would be required
to isolate an information gain attributable specifically to the window
construction. Similarly, posterior shifts measured from a single mock cannot
establish window-induced bias without an ensemble of independent realizations.

The remainder of this paper is organized as follows.  In
Section~\ref{sec:statistics_windows}, we define the three radial windows and
describe their implementation with \textsc{Hermes}.  In
Section~\ref{sec:simulation_data}, we introduce the \textsc{Kun} and
\textsc{Jiutian} simulations, construct the Gaussian-process emulators, and
validate their accuracy.  Section~\ref{sec:inference} presents the likelihood
analysis and cosmological constraints.  We discuss the results and
summarize our conclusions in Section~\ref{sec:discussion}.

\section{Statistics and Window Functions}
\label{sec:statistics_windows}

In this section, we use the \textsc{Hermes} framework to formulate radial binning in two-point correlation-function measurements as a windowed translation of the density field and establish the correspondence between the resulting configuration-space statistic and its Fourier-space response. We then introduce the radial windows adopted in our full-shape analysis and discuss how their different scale weightings give rise to distinct filtered statistics. Throughout this paper, \(W(\mathbf{r};R)\) denotes a window function in configuration space, whereas \(\hat{W}(\mathbf{k};R)\) denotes its Fourier-space counterpart; for isotropic windows, these are written as \(W(r;R)\) and \(\hat{W}(k;R)\), respectively.   

\subsection{In-situ formulation of translations and radial binning windows}

We first formulate the two-point statistic directly in configuration space.  For a
fixed displacement $\mathbf{r}$, define the translation operator
\begin{equation}
    \mathcal{T}_{\mathbf{r}}n(\mathbf{x})
    \equiv n(\mathbf{x}+\mathbf{r}),
    \label{eq:translation_operator}
\end{equation}
where $n(\mathbf{x})$ denotes a number-density field.  A pair at separation
$\mathbf{r}$ is therefore represented by the overlap of the original field and
its translated copy, evaluated at the same spatial location $\mathbf{x}$.  This
is the in-situ viewpoint: the separation is carried by the translation operator,
whereas the final contraction is local in $\mathbf{x}$.

An isotropic radial bin is a weighted superposition of such translations.  Let
$W(\mathbf{r};R)$ be a configuration-space window centred on the characteristic
separation $R$, normalized as $\int d^3\mathbf{r}\,W(\mathbf{r};R)=1$.  The
translated and binned field is
\begin{equation}
    n_W(\mathbf{x};R)
    \equiv
    \int d^3\mathbf{r}\,
    W(\mathbf{r};R)\,
    \mathcal{T}_{\mathbf{r}}n(\mathbf{x})
    =
    \int d^3\mathbf{r}\,
    W(\mathbf{r};R)n(\mathbf{x}+\mathbf{r}).
    \label{eq:insitu_filtered_field}
\end{equation}
Thus, radial binning is not an operation applied after pair counting; it is
encoded in the field translation itself.  A thin spherical shell recovers the
usual isotropic statistic at an exact separation, a finite shell gives the
conventional binned statistic, and a smooth or signed kernel defines a more
general weighted statistic.  In particular, the cosine kernel introduced below
is not positive definite and should be interpreted as a weighted overlap rather
than a literal count of pairs within a bin.

For two catalogues $A$ and $B$, the corresponding unnormalized windowed pair
term can be written as the in-situ contraction
\begin{equation}
    P_{AB,W}(R)
    =
    \int d^3\mathbf{x}\,
    n_A(\mathbf{x})n_{B,W}(\mathbf{x};R).
    \label{eq:insitu_pair_overlap}
\end{equation}
After applying the usual catalogue normalizations, Eq.~\ref{eq:insitu_pair_overlap}
generates the $DD_W$, $DR_W$, and $RR_W$ terms.  The generalized Landy--Szalay
estimator is consequently
\begin{equation}
    \widetilde{\xi}_{W}(R)
    =
    \frac{DD_W(R)-2DR_W(R)+RR_W(R)}{RR_W(R)}.
    \label{eq:LS}
\end{equation}
For a statistically homogeneous density-contrast field, the ensemble analogue
is
\begin{equation}
    \xi_W(R)
    =
    \int d^3\mathbf{r}\,
    W(\mathbf{r};R)
    \left\langle
    \delta(\mathbf{x})\delta(\mathbf{x}+\mathbf{r})
    \right\rangle.
    \label{eq:xi_window_configuration}
\end{equation}

The Fourier-space response follows from the same translation operation.  A
Fourier mode is an eigenfunction of translation,
$\mathcal{T}_{\mathbf{r}}e^{i\mathbf{k}\cdot\mathbf{x}}
=e^{i\mathbf{k}\cdot\mathbf{r}}e^{i\mathbf{k}\cdot\mathbf{x}}$.
Accordingly, the response of the radial window is
\begin{equation}
    \hat{W}(k;R)
    \equiv
    \int d^3\mathbf{r}\,
    W(\mathbf{r};R)e^{i\mathbf{k}\cdot\mathbf{r}},
    \label{eq:window_fourier_response}
\end{equation}
which depends only on $k=|\mathbf{k}|$ for an isotropic window.  The windowed
correlation statistic is then
\begin{equation}
    \xi_W(R)
    =
    \frac{1}{2\pi^2}
    \int_0^\infty \hat{W}(k;R)P(k)k^2\,dk.
    \label{eq:xi_general}
\end{equation}
For an infinitesimally thin shell,
$W(\mathbf{r};R)=\delta_{\rm D}(r-R)/(4\pi R^2)$, angular averaging gives
$\hat{W}(k;R)=j_0(kR)=\sin(kR)/(kR)$, and Eq.~\ref{eq:xi_general} reduces to the
standard isotropic two-point correlation function,
\begin{equation}
    \xi(R)
    =
    \frac{1}{2\pi^2}
    \int_0^\infty \frac{\sin(kR)}{kR}P(k)k^2\,dk.
    \label{eq:xi_standard}
\end{equation}
This establishes a direct correspondence between the translation/binning
operation in configuration space and the mode weighting in Fourier space.

The \textsc{Hermes} algorithm implements these in-situ contractions efficiently
in a multiresolution basis \citep{Feng2007_BeylkinCramer}.
At resolution level $j$, the number-density field is expanded as
\begin{equation}
    n(\mathbf{x})
    =
    \sum_l s_l^{\,j}\phi_{j,l}(\mathbf{x}),
    \label{eq:density_scaling_expansion}
\end{equation}
where the compactly supported scaling functions $\phi_{j,l}$ represent
localized spatial elements.  Projecting the combined translation and radial
window onto the same basis gives
\begin{equation}
    \widetilde{s}_l^{\,j}(R)
    =
    \sum_m w_{l,m}^{\,j}(R)s_m^{\,j},
    \qquad
    n_W^{\,j}(\mathbf{x};R)
    =
    \sum_l\widetilde{s}_l^{\,j}(R)\phi_{j,l}(\mathbf{x}),
    \label{eq:filtered_scaling_coefficients}
\end{equation}
where \(w_{l,m}^{j}(R)\) is the \((l,m)\)-th element of the matrix representation \(\mathbf{W}^{j}(R)\) of the window operator; that is,
\(\bigl[\mathbf{W}^{j}(R)\bigr]_{lm}=w_{l,m}^{j}(R)\).
The configuration-space overlap in Eq.~\ref{eq:insitu_pair_overlap} therefore
reduces, up to the catalogue and basis normalizations, to
\begin{equation}
    P_{AB,W}(R)
    =
    \sum_l s_{A,l}^{\,j}\widetilde{s}_{B,l}^{\,j}(R)
    =
    \bigl(\mathbf{s}_A^{\,j}\bigr)^{\mathsf T}
    \mathbf{W}^{\,j}(R)\mathbf{s}_B^{\,j}.
    \label{eq:DD_inner_product}
\end{equation}
The same operation yields $DD_W$, $DR_W$, and $RR_W$ by selecting the
appropriate data or random coefficients.  Direct pair enumeration is thus
replaced by filtering followed by an in-situ inner product, while changing the
radial bin requires only a different window matrix.  Detailed derivations of the
multiresolution representation and fast summation are given by
\citet{Feng2007_BeylkinCramer,Yue2024_PairCounting,Ju2024_InSituMultipole}.

\subsection{Window functions for the full-shape analysis}
\label{subsec:filtered_2pcf}
The purpose of introducing different window functions is to construct complementary two-point statistics that probe the same underlying density field with different radial weightings and, consequently, different responses to Fourier modes. The conventional two-point correlation function provides a natural reference, but its finite radial binning and spherical averaging determine how information from the power spectrum is mixed across scales. We therefore consider three finite-width window functions: a conventional shell window, a quasi-Gaussian shell window, and a cosine window. The first two provide relatively smooth spherical averages of the density field, whereas the cosine window introduces a distinct oscillatory weighting in Fourier space. Comparing these statistics allows us to assess whether alternative window functions retain complementary full-shape information and improve cosmological parameter constraints.

As a theoretical reference, the ideal infinitesimally thin spherical-shell window is given by
\begin{equation}
    \hat{W}_{\mathrm{thin\text{-}shell}}(k;R)
    =j_0(kR)=
    \frac{\sin(kR)}{kR},
    \label{eq:Window_shell}
\end{equation}
which corresponds to the standard isotropic 2PCF evaluated at an exact separation $R$. In practice, however, the correlation function is measured over a finite radial interval. The ideal shell window is therefore used only as a limiting reference, while the following three finite-width windows are employed in the full-shape analysis.

\begin{itemize}

\item \textbf{Finite-width shell window.}

Conventional pair counting for a binned two-point correlation function can be represented by a finite-width spherical-shell window. To construct this window, we first define the normalized spherical top-hat window in configuration space as
\begin{equation}
    {W}_{\rm sphere}(\mathbf{r};R)
    =
    \frac{1}{(4\pi/3)R^3}
    \Theta(R-r),
    \label{eq:Window_sphere_r}
\end{equation}
where $\Theta$ is the Heaviside step function. This window assigns a uniform weight to all points inside a sphere of radius $R$ and zero weight outside the sphere, with the normalization chosen such that its integral over volume is unity. Its Fourier transform is
\begin{equation}
    \hat{W}_{\mathrm{sphere}}(k;R)
    =
    \frac{3}{(kR)^3}
    \left[
    \sin(kR)-kR\cos(kR)
    \right].
    \label{eq:Window_sphere_k}
\end{equation}

A finite-width spherical shell can be constructed by subtracting two spherical top-hat windows with different radii. For a shell centred at \(R\), with inner and outer radii \(R_-=R-h/2\) and \(R_+=R+h/2\), respectively, the corresponding Fourier-space window is
\begin{equation}
\begin{aligned}
    \hat{W}_{\mathrm{shell}}(k;R,h)
    =
    \frac{
        V_{+}\,
        \hat{W}_{\mathrm{sphere}}(k;R_+)
        -
        V_{-}\,
        \hat{W}_{\mathrm{sphere}}(k;R_-)
    }
    {V_{+}-V_{-}},
\end{aligned}
\label{eq:Window_sphere_h}
\end{equation}
where
\begin{equation}
V_{\pm}
=
\frac{4\pi}{3}
\left(R\pm\frac{h}{2}\right)^3
\end{equation}
are the volumes of spheres with radii \(R_\pm\). This construction corresponds to averaging the density field over a spherical shell of finite radial thickness \(h\). The associated filtered statistic is denoted by \(\xi_{\rm shell}\) and is adopted as the conventional binned-2PCF reference in our analysis.

Mathematically, equation~\eqref{eq:Window_sphere_h} can be viewed as a ratio of centred finite differences about the radius \(R\). Defining the relative shell thickness as
\(\Delta_R\equiv h/R\), the symmetry of the boundaries \(R_-\) and \(R_+\) causes all corrections linear in \(\Delta_R\) to cancel. Consequently, the thin-shell approximation is accurate up to corrections of order \(\Delta_R^2\). Expanding equation~\eqref{eq:Window_sphere_h} at fixed \(kR\) gives
\begin{equation}
\begin{aligned}
\hat{W}_{\mathrm{shell}}(k;R,h)
=
j_0(kR)
 +&
\frac{1}{12}\Delta_R^2
\Big[
\cos(kR) -j_0(kR)\\
& -\frac{1}{2}(kR)^2j_0(kR)
\Big]
+
\mathcal{O}\left(\Delta_R^4\right).
\end{aligned}
\label{eq:centered-shell-expansion}
\end{equation}
The leading finite-width correction for the centred-shell convention is therefore quadratic in \(\Delta_R\), and a cosine contribution first appears at this order. Because the correction also contains terms proportional to \(j_0(kR)\), it should not be interpreted as a pure cosine admixture. Moreover, the quantity in square brackets vanishes as \(k\rightarrow0\), ensuring that the normalization
\(\hat{W}_{\mathrm{shell}}(0;R,h)=1\) is preserved.

For comparison, consider the convention adopted by \citet{Yue2024_PairCounting}, in which the inner and outer shell radii are denoted by \(R\) and \(R+h\), respectively. When \(R\) is retained as the radial label, this construction corresponds to a forward-difference representation. Expanding its Fourier-space response at fixed \(kR\) through linear order in \(\Delta_R\) gives
\begin{equation}
\begin{aligned}
    \hat{W}_{\mathrm{shell}}^{\mathrm{forward}}(k;R,h)
    ={}&
    \left(1-\frac{\Delta_R}{2}\right)
    j_0(kR)
    +
    \frac{\Delta_R}{2}\cos(kR)
    +
    \mathcal{O}\!\left(\Delta_R^2\right).
\end{aligned}
\label{eq:thin-shell-approx-window}
\end{equation}

The linear cosine contribution in equation~\eqref{eq:thin-shell-approx-window} is closely related to the use of the inner radius as the reference scale. Shifting the radial label from the inner boundary to the shell midpoint gives
\begin{equation}
\begin{aligned}
    j_0\!\left[
        k\left(R+\frac{h}{2}\right)
    \right]
    ={}&
    j_0(kR)
    +
    \frac{\Delta_R}{2}
    \left[
        \cos(kR)-j_0(kR)
    \right]
    +
    \mathcal{O}\!\left(\Delta_R^2\right),
\end{aligned}
\label{eq:shell-centre-shift}
\end{equation}
Thus, the cosine term appearing at linear order for the interval \([R,R+h]\) primarily accounts for the half-bin displacement between the inner boundary and the shell centre. When the same shell is labelled by its midpoint, this linear contribution is absorbed into the definition of the reference radius, and the remaining finite-width correction begins at quadratic order.

The underlying sine and cosine factors have oscillatory phases that are in quadrature. A finite shell thickness can therefore modify both the amplitude and the phase weighting of Fourier modes. In the forward-difference representation, the phase-shifted term appears at linear order because the shell is labelled by its inner boundary. In the centred representation adopted in our analysis, it enters through the leading non-vanishing correction at quadratic order. This difference results from the radial labelling convention and does not correspond to a difference in the underlying physical information. Nevertheless, within a finitely sampled data vector, the finite-width shell and explicitly cosine-weighted statistics can provide partially non-redundant projections of the power spectrum, even though both are deterministic transformations of the same underlying field and do not create new physical information.

\item \textbf{Quasi-Gaussian shell window.}

To obtain a smoother radial weighting, we introduce a quasi-Gaussian shell centred at separation $R$. Its real-space form is
\begin{equation}
    W_{\mathrm{Gs}}(r;R,h)
    =
    N
    \left[
    e^{-(r-R)^2/(2h^2)}
    +
    e^{-(r+R)^2/(2h^2)}
    \right],
    \label{eq:Window_Gs_r}
\end{equation}
where
\begin{equation}
    N
    =
    \frac{1}
    {\sqrt{32\pi^3}\,h\,(R^2+h^2)}
\end{equation}
is the normalization constant. Its Fourier-space representation is
\begin{equation}
    \hat{W}_{\mathrm{Gs}}(k;R,h)
    =
    \left[
    \frac{R^2}{R^2+h^2}
    j_0(kR)
    +
    \frac{h^2}{R^2+h^2}
    \cos(kR)
    \right]
    e^{-k^2h^2/2}.
    \label{eq:Window_Gs_k}
\end{equation}
Thus, the quasi-Gaussian window is a weighted combination of the conventional spherical-shell response \(j_0(kR)\) and a cosine response. The underlying sine and cosine oscillations differ in phase by \(\pi/2\), although the amplitude of the \(j_0\) component is additionally modulated by the factor \(1/(kR)\). The cosine term therefore introduces a phase-shifted weighting of Fourier modes relative to the conventional shell response. Its relative contribution increases with \(h/R\), while the Gaussian factor \(\exp(-k^2h^2/2)\) smoothly suppresses the response at high \(k\). In the limit \(h\rightarrow0\), the conventional thin-shell response is recovered.

\item \textbf{Cosine window.}

The finite-width shell and quasi-Gaussian shell windows both retain a substantial contribution from the spherical-averaging response \(j_0(kR)\). To construct a statistic with a qualitatively different Fourier-space weighting, we introduce a Gaussian-smoothing cosine window. Because the filtered statistics considered in this work are most directly characterized by their Fourier-space responses, we define this window as
\begin{equation}
    \hat{W}_{\mathrm{cos}}(k;R,h)
    =
    \cos(kR)e^{-k^2h^2}.
    \label{eq:Window_cos_k}
\end{equation}
The corresponding configuration-space radial kernel behaves as,
\begin{equation}
\begin{aligned}
    W_{\mathrm{cos}}(r;R,h)
    =
    \frac{1}{16\pi^{3/2}h^3 r}
    \Bigg[
    &(r+R)
    \exp\left[-\frac{(r+R)^2}{4h^2}\right] \\
    &+
    (r-R)
    \exp\left[-\frac{(r-R)^2}{4h^2}\right]
    \Bigg].
\end{aligned}
\label{eq:Window_cos_r}
\end{equation}
This real-space expression is shown mainly to illustrate the radial structure of the kernel. It indicates that the cosine window is localized around the characteristic scale $R$, with a radial width controlled by $h$, but it should not be interpreted as a conventional positive-definite spherical-shell averaging window. Instead, it assigns scale-dependent positive and negative weights to different separations.

The main motivation for this window is more transparent in Fourier space. Unlike the shell-like windows, \(\hat{W}_{\mathrm{cos}}\) contains no \(j_0(kR)\) contribution and is therefore not subject to the \(1/(kR)\) amplitude modulation associated with spherical averaging.  Its oscillatory response is shifted in phase by \(\pi/2\) relative to the sine factor underlying \(j_0(kR)\), while the Gaussian envelope smoothly suppresses the response at high \(k\). As a result, the corresponding statistic probes a different combination of Fourier modes from those measured by the conventional shell-like windows.

\end{itemize}

\begin{figure}
	\includegraphics[width=\columnwidth]{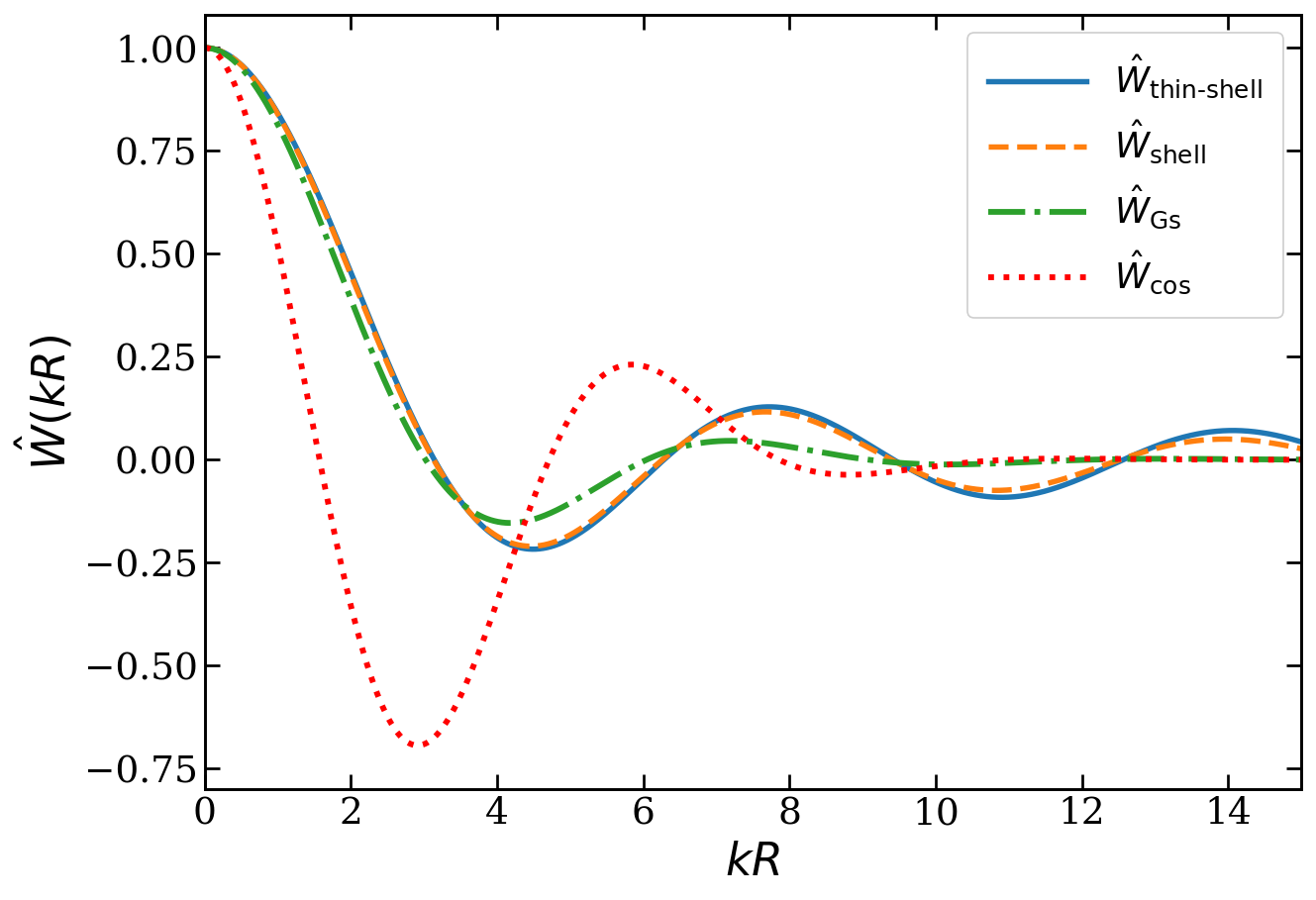}
    \caption{Four window functions in Fourier space. The plot is shown for a fixed relative thickness $\Delta_R = h/R = 0.2$. The blue solid curve denotes the theoretical top-hat shell window $\hat{W}_{\mathrm{thin\text{-}shell}}$; the orange dashed curve corresponds to the finite-width shell window $\hat{W}_{\mathrm{shell}}$; the green dash--dotted curve shows the quasi-Gaussian shell window $\hat{W}_{\mathrm{Gs}}$; and the red dotted curve depicts the cosine window $\hat{W}_{\mathrm{cos}}$.}
    \label{fig:fig_window}
\end{figure}

Figure~\ref{fig:fig_window} compares the ideal thin-shell response with the three finite-width windows in Fourier space for a fixed relative width of \(\Delta_R=h/R=0.2\). The finite-width shell and quasi-Gaussian shell windows exhibit broadly similar oscillatory behaviour because both contain contributions related to \(j_0(kR)\) and \(\cos(kR)\), although with different relative weights and damping rates. Their response amplitudes decrease as \(kR\) increases. By contrast, the cosine window has a distinctly phase-shifted oscillatory pattern with a more pronounced response at intermediate \(kR\). 

\begin{figure}
    \centering
    \includegraphics[width=\columnwidth]{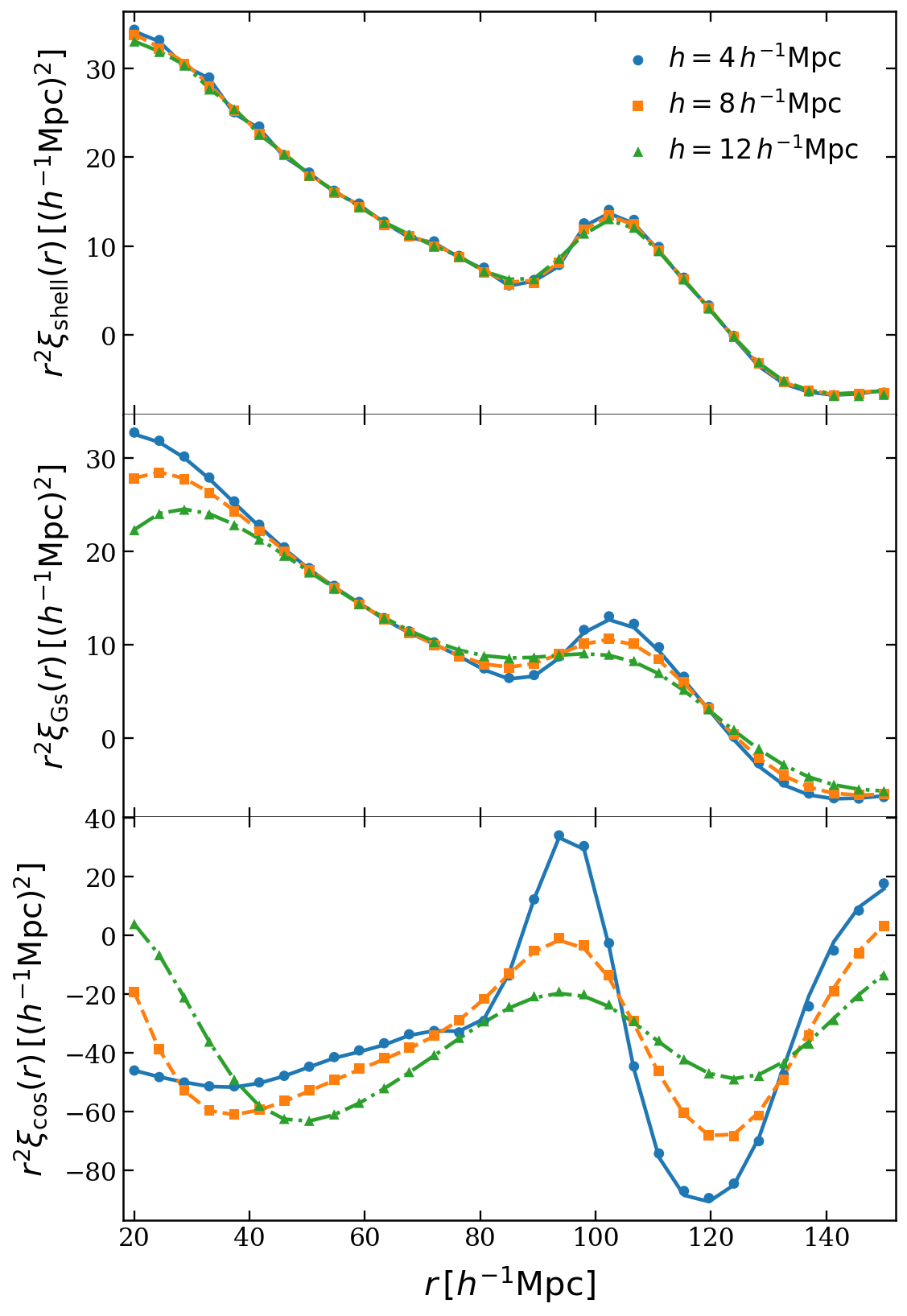}
    \caption{
    Comparison of the two-point correlation function shapes measured with three different window functions and smoothing scales. 
    The results are shown for $h=4\,h^{-1}{\rm Mpc}$, $h=8\,h^{-1}{\rm Mpc}$, and $h=12\,h^{-1}{\rm Mpc}$. 
    From top to bottom, the panels correspond to the smoothed conventional shell window $\hat{W}_{\rm shell}$, the quasi-Gaussian shell window $\hat{W}_{\rm Gs}$, and the cosine window $\hat{W}_{\rm cos}$, respectively. 
    Compared with the conventional smoothed shell window and the quasi-Gaussian shell window, the cosine window exhibits a significantly larger response amplitude, indicating that it is more sensitive to the corresponding scale-dependent clustering features.
    }
    \label{fig:diff_h_windows}
\end{figure}

The corresponding configuration-space statistics are shown in Fig.~\ref{fig:diff_h_windows} for several smoothing scales. The finite-width shell and quasi-Gaussian shell statistics exhibit broadly similar 2PCF shapes, reflecting the related \(j_0(kR)\) and cosine contributions in their Fourier-space kernels. By contrast, the cosine statistic displays a more pronounced oscillatory structure and a larger response amplitude over the range of separations shown. This behaviour is not a scale-independent rescaling of the conventional 2PCF; rather, it arises from the distinct, phase-shifted Fourier-mode weighting imposed by \(\hat{W}_{\mathrm{cos}}\). 

For convenience, we denote the correlation functions measured with the three finite-width kernels as $\xi_{\mathrm{shell}}$, $\xi_{\mathrm{Gs}}$, and $\xi_{\mathrm{cos}}$, respectively. In the following sections, we use these filtered two-point statistics to investigate their individual and joint performance in full-shape cosmological parameter inference.

\section{Simulation and emulator}
\label{sec:simulation_data}

\noindent$\bullet$ \textbf{Kun simulation suite.}

In this work, we use the \textsc{Kun}\footnote{\url{https://kunsimulation.readthedocs.io}} simulation suite as a training set for our emulator \citep{Kun}. The \textsc{Kun} suite is part of the broader \textsc{Jiutian} simulation program developed for CSST-related cosmological applications \citep{Kun, Chen2025EmulatorII, Zhou2025EmulatorIII, Chen2026}. Other simulations in the program cover different resolutions, cosmological models, neutrino scenarios, dark-matter and dark-energy models, zoom-in regions, and mock galaxy catalogue constructions~\citep{universe11070212,Yu_2026,2023MNRAS.526.3156H,2019ApJ...875L..11Z,2024ApJ...966..236L,2024MNRAS.529.4958P,2024MNRAS.529.4015G,tan2025semianalyticalmockgalaxycatalog,wei2025mockobservationscsstmission,Wei_2026}. The suite consists of 129 gravity-only $N$-body simulations sampling an eight-dimensional $w_0w_a$CDM+$\sum m_\nu$ parameter space, with
$\Omega_{\rm b}\in[0.04,0.06]$,
$\Omega_{\rm cb}\in[0.24,0.40]$,
$n_{\rm s}\in[0.92,1.00]$,
$H_0\in[60,80]~{\rm km~s^{-1}~Mpc^{-1}}$,
$A_{\rm s}\in[1.70,2.50]\times10^{-9}$,
$w_0\in[-1.30,-0.70]$,
$w_a\in[-0.50,0.50]$,
and
$\sum m_\nu\in[0,0.30]~{\rm eV}$.

The non-fiducial cosmologies are generated using a Sobol sequence \citep{sobol1967}, providing an approximately uniform coverage of the parameter space for emulator training. Each realization evolves $3072^3$ particles in a periodic box of side length $1\,h^{-1}{\rm Gpc}$.
All initial conditions share the same phase and the fixed amplitude to reduce the impact of cosmic variance \citep{2016MNRAS.462L...1A}.

To construct a common tracer sample, the \textsc{Rockstar} haloes in each \textsc{Kun} catalogue are ranked in descending order of mass, and the most massive haloes are retained to match a fixed number density of $5\times10^{-3}\,(h^{-1}{\rm Mpc})^{-3}$. The filtered two-point correlation functions measured from the full set of 129 simulations are used to train and validate the Gaussian Process emulator. Although the emulator spans the full eight-dimensional parameter space, the likelihood analysis presented in this work varies only $\Omega_{\rm m}$, $\sigma_8$, and $H_0$, together with an effective amplitude parameter $b$, while all remaining cosmological parameters are fixed to their fiducial values.
Here, $\Omega_{\rm m} = \Omega_{\rm cb} + \Omega_{\nu}$ includes the contribution of massive neutrinos.

\noindent$\bullet$ \textbf{Jiutian-2G simulation.}

The mock measurements and covariance matrices are constructed from the \textsc{Jiutian}-2G simulation \citep{Jiutian}, another component of the CSST simulation programme. The simulation adopts the fiducial \textit{Planck} 2018 $\Lambda$CDM cosmology \citep{collaboration2020planck} with $\Omega_{\rm m}=0.3111$,
$\Omega_\Lambda=0.6889$,
$\Omega_{\rm b}=0.049$,
$n_{\rm s}=0.9665$,
$\sigma_8=0.8111$,
and $H_0=67.66~{\rm km~s^{-1}~Mpc^{-1}}$, and evolves $6144^3$ particles in a periodic box of side length $2\,h^{-1}{\rm Gpc}$.

\begin{figure*}
    \centering
    \includegraphics[width=\textwidth]{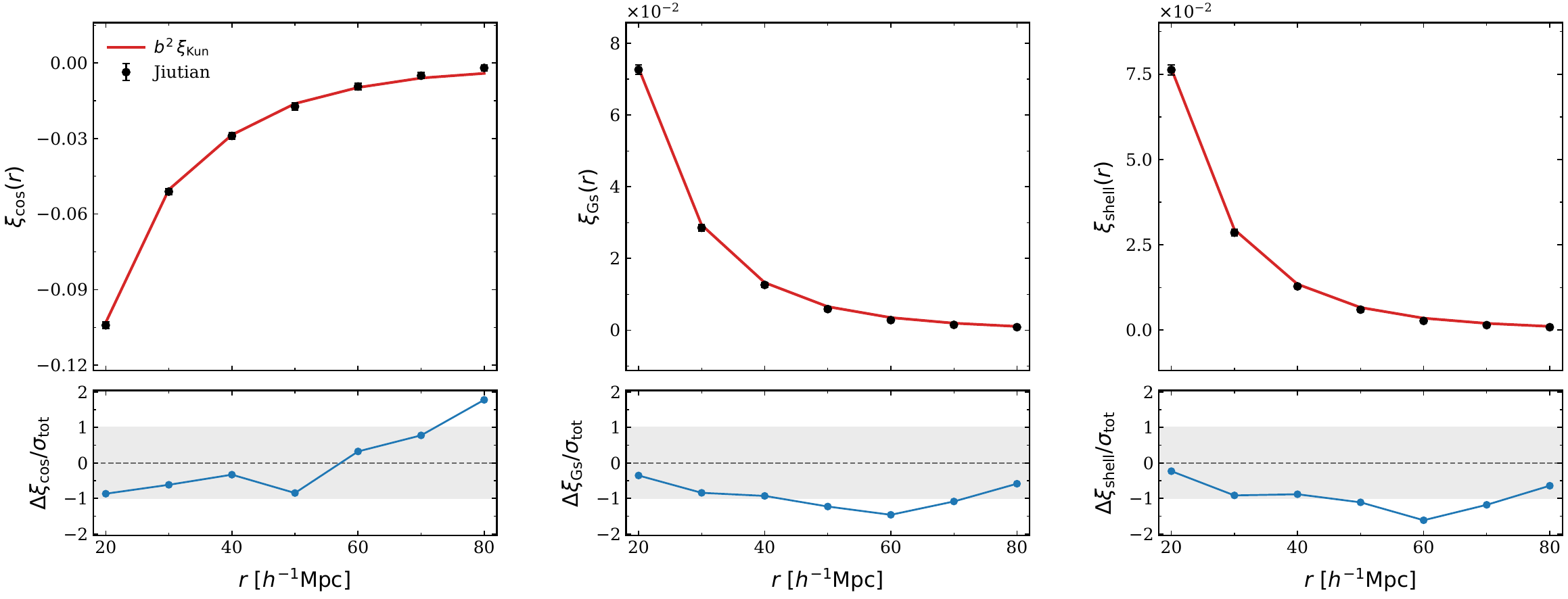}
    \caption{
    Comparison between the Jiutian mock measurements and the Kun-based emulator predictions for $h=4\,h^{-1}{\rm Mpc}$, using 7 radial points over $20$--$80\,h^{-1}{\rm Mpc}$.
    From left to right, the columns correspond to the cosine window, the quasi-Gaussian shell window, and the finite-width shell window, respectively.
    The upper panels show the Jiutian measurements (black points) and the emulator predictions rescaled by a common effective amplitude parameter (red curves), where $\xi_{\rm Kun}$ denotes the emulator prediction evaluated at the fiducial cosmology.
    The error bars represent the total uncertainty, $\sigma_{{\rm tot},i}=\sqrt{C_{{\rm tot},ii}}$, including both the statistical data covariance and the emulator interpolation covariance.
    The lower panels show the normalized residuals, $\Delta\xi/\sigma_{\rm tot}$, where $\Delta\xi=\xi_{\rm Jiutian}-b^2\xi_{\rm Kun}$.
    The dashed lines indicate zero residual, while the shaded regions represent the $\pm1\sigma$ error intervals.
    A single effective amplitude parameter is fitted jointly to all three windows.
    }
    \label{fig:jiutian_kun_amplitude}
\end{figure*}

The \textsc{Kun} halo catalogues used here are identified using the Rockstar algorithm, whereas \textsc{Jiutian}-2G employs the friends-of-friends (FoF) algorithm.
To improve the comparability of the two tracer samples, the real-space halo catalogues at $z=0.5$ from both the \textsc{Kun} and \textsc{Jiutian}-2G simulations are selected by ranking haloes in descending order of mass and retaining the most massive objects to match a fixed number density of $5\times10^{-3}\,(h^{-1}{\rm Mpc})^{-3}$.
Since number-density matching does not guarantee identical clustering properties, we further introduce an effective amplitude parameter $b$ in Section~\ref{subsec:data_cov_likelihood} to account for the overall clustering-amplitude difference between the two tracer samples. The validity of this approximation is examined in Fig.~\ref{fig:jiutian_kun_amplitude}.

Figure~\ref{fig:jiutian_kun_amplitude} presents a comparison between the Jiutian-2G measurements and the emulator predictions based on the Kun simulations after introducing a common effective amplitude parameter.
Following amplitude rescaling, the emulator predictions reasonably reproduce the overall trends of the three window statistics, with most normalized residuals lying within $\pm1\sigma_{\rm tot}$ and the remaining deviations within approximately $2\sigma_{\rm tot}$. The fitted effective amplitude is close to unity, as may be expected for mass-ranked halo samples with matched number densities and the same fiducial cosmology. These results support the use of a common effective amplitude parameter for approximate matching within the adopted fitting range and statistical precision. Nevertheless, this parameter primarily adjusts the overall clustering amplitude and does not demonstrate that all scale-dependent differences arising from the use of different halo finders are fully accounted for.
Such residual differences may affect cosmological parameter inference, and their potential impact is further discussed in Section~\ref{sec:discussion}.

For mock observation, we used a $(1000\,h^{-1}{\rm Mpc})^{3}$ subvolume extracted from the \textsc{Jiutian}-2G simulation. The filtered two-point correlation functions measured from this subsample are used as the mock observational data vector throughout this work. The covariance matrix is estimated by dividing the full $(2000\,h^{-1}{\rm Mpc})^{3}$ \textsc{Jiutian}-2G volume into $5\times5\times5=125$ non-overlapping sub-boxes of side length $400\,h^{-1}{\rm Mpc}$ and measuring the corresponding filtered statistics in each sub-box.

\subsection{Gaussian Process Emulator Construction}
\label{subsec:gp_emulator}

To enable efficient cosmological parameter inference, simulation-based emulators have become a widely used tool in large-scale structure analyses. 
They provide fast interpolations of clustering observables across cosmological parameter space and are therefore well suited for repeated likelihood evaluations in MCMC analyses. 
Representative examples include the Aemulus project \citep{DeRose2019_AemulusI}, the BACCO emulator \citep{Angulo2021_BACCO}, and EuclidEmulator2 \citep{Knabenhans2021_EuclidEmulator2}, which have demonstrated the effectiveness of emulation techniques for predicting galaxy clustering statistics or nonlinear matter power spectra over broad cosmological parameter spaces. 
Following the same simulation-emulation philosophy as the CSST Emulator, which is based on the \textsc{Kun} simulation suite and provides percent-level nonlinear matter power spectrum predictions in an extended cosmological parameter space \citep{Kun}, we construct a dedicated Gaussian Process (GP) emulator for the real-space filtered two-point correlation functions used in this work \citep{Rasmussen2006}.

The \textsc{Kun} simulations are generated from an eight-dimensional cosmological design space, including parameters such as $\Omega_{\rm {cb}}$, $\Omega_{\rm b}$, $H_0$, $n_s$, $A_s$, $w_0$, $w_a$, and $\sum m_\nu$. 
In the released parameter table, however, the derived quantities $\Omega_{\rm m}$ and $\sigma_{8}$ are also provided. 
These parameters are not independent of the original design parameters, but are often more directly connected to the clustering amplitude and matter content probed by large-scale structure statistics. 
In this work, we therefore construct the emulator input vector using the set of parameters.
\begin{equation}
\boldsymbol{\theta}
=
(\Omega_{\rm b}, H_0, n_s, w_0, w_a, \sum m_\nu, \Omega_m, \sigma_8),
\end{equation}

The emulator models the mapping from cosmological parameters to the filtered correlation-function data vector,
\begin{equation}
\boldsymbol{\theta}
\longrightarrow
\mathbf{y}_W(\boldsymbol{\theta})
=
\left\{
\xi_W(R_1),\xi_W(R_2),\dots,\xi_W(R_{N_R})
\right\},
\end{equation}
where the subscript $W$ denotes the adopted radial window, and $N_R$ denotes the number of radial points included in the correlation-function data vector. 
In the analysis below, we consider different choices of $N_R$, such as 7 and 10 radial points, to test the impact of radial sampling on the final parameter constraints. 
We train separate GP emulators for the different window choices considered in this work.

We use Gaussian Process regression to emulate the filtered correlation-function data vector. 
For each window choice, the emulator treats the correlation-function values at different radial bins as output components and learns their dependence on the cosmological input parameters. 
Following the standard GP formulation \citep{Rasmussen2006}, the function value at a cosmological parameter point is assumed to be drawn from a Gaussian process,
\begin{equation}
    f(\boldsymbol{\theta})
    \sim
    \mathcal{GP}
    \left[
    m(\boldsymbol{\theta}),
    k(\boldsymbol{\theta},\boldsymbol{\theta}')
    \right],
\end{equation}
where $m(\boldsymbol{\theta})$ is the mean function and $k(\boldsymbol{\theta},\boldsymbol{\theta}')$ is the covariance kernel. 
In practice, after standardizing the training outputs, we take the mean function to be zero.

We adopt a kernel given by the product of a constant kernel and a squared-exponential (radial-basis-function; RBF) kernel,
\begin{equation}
    k(\boldsymbol{\theta},\boldsymbol{\theta}')
    =
    C\,k_{\rm RBF}(\boldsymbol{\theta},\boldsymbol{\theta}'),
\end{equation}
with
\begin{equation}
    k_{\rm RBF}(\boldsymbol{\theta},\boldsymbol{\theta}')
    =
    \exp\left[
    -\frac{1}{2}
    \sum_i
    \frac{(\theta_i-\theta_i')^2}{\ell_i^2}
    \right],
\end{equation}
where $C$ is the constant kernel amplitude and $\ell_i$ is the characteristic length scale associated with the $i$-th input parameter.
Before training, the input parameters are standardized to zero mean and unit variance. 
The output data vectors are also standardized at each radial bin to improve numerical stability and to avoid giving disproportionate weight to bins with larger numerical amplitudes.

For a new cosmological parameter point $\boldsymbol{\theta}_*$, the GP predictive distribution is Gaussian. 
For a given output component, the predictive mean and covariance are
\begin{equation}
\mu_*(\boldsymbol{\theta}_*)
=
\mathbf{k}_*^{\rm T}
(\mathbf{K}+\alpha\mathbf{I})^{-1}
\mathbf{y},
\end{equation}
and
\begin{equation}
{\rm Cov}(f_*)
=
k(\boldsymbol{\theta}_*,\boldsymbol{\theta}_*)
-
\mathbf{k}_*^{\rm T}
(\mathbf{K}+\alpha\mathbf{I})^{-1}
\mathbf{k}_* .
\end{equation}
Here $\mathbf{K}$ is the covariance matrix evaluated between training samples, $\mathbf{k}_*$ is the cross-covariance vector between the test point and the training samples, $\mathbf{y}$ denotes the standardized training output, and $\alpha$ is a small diagonal regularization term used for numerical stability.

The kernel hyperparameters are determined by maximizing the GP log marginal likelihood,
\begin{equation}
\ln \mathcal{L}
=
-\frac{1}{2}
\mathbf{y}^{\rm T}
(\mathbf{K}+\alpha\mathbf{I})^{-1}
\mathbf{y}
-\frac{1}{2}
\ln |\mathbf{K}+\alpha\mathbf{I}|
-\frac{N_{\rm train}}{2}\ln(2\pi),
\end{equation}
where $N_{\rm train}$ is the number of training cosmologies. 
Multiple optimizer restarts are performed to reduce the chance of convergence to a local optimum in the hyperparameter space. For the practical implementation of the GP emulator, we use the \textsc{scikit-learn} Python library \citep{pedregosa2012}.

We split the 129 cosmological models in the \textsc{Kun} suite into 100 training samples and 29 independent test samples. 
The emulator is trained on the 100-model training set, while its predictive accuracy is evaluated on the remaining 29 cosmologies that are not used during training.

To validate the accuracy of the emulator, we evaluate its prediction error on the independent test cosmologies. 
For each radial bin, we define the absolute fractional error as
\begin{equation}
    \epsilon(R_i)
    =
    \left|
    \frac{\xi_{\rm emu}(R_i)-\xi_{\rm sim}(R_i)}
    {\xi_{\rm sim}(R_i)}
    \right| ,
\end{equation}
where $\xi_{\rm sim}$ denotes the correlation function measured directly from the simulation and $\xi_{\rm emu}$ is the emulator prediction.

\begin{figure}
    \centering
    \includegraphics[width=\columnwidth]{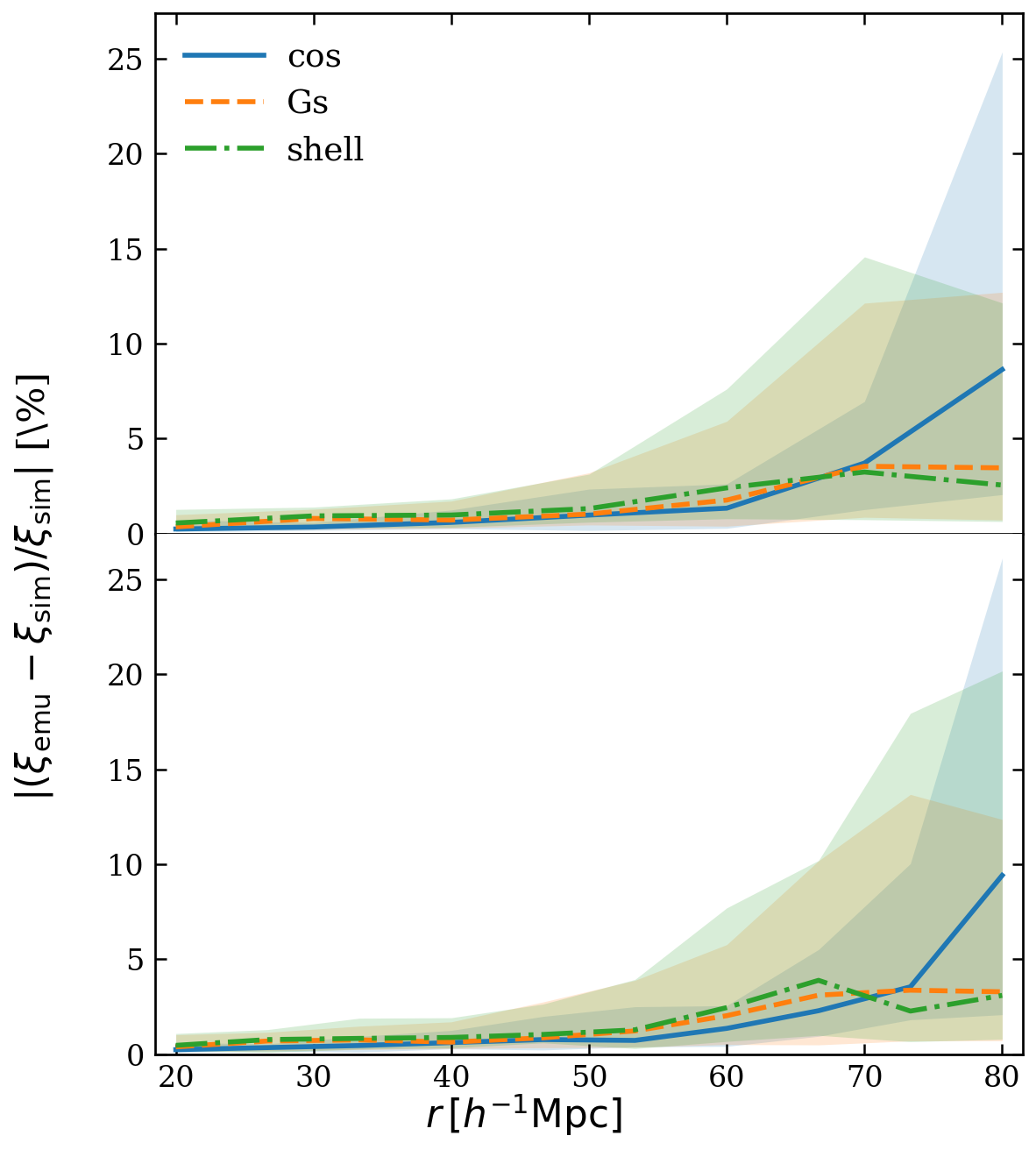}
    \caption{
    Scale dependence of the emulator prediction error over the independent test cosmologies for the $h=4\,h^{-1}{\rm Mpc}$ windows.
    The upper and lower panels show the results obtained using 7 and 10 radial bins, respectively.
    The curves show the median absolute fractional error,
    $\epsilon(r)=|(\xi_{\rm emu}-\xi_{\rm sim})/\xi_{\rm sim}|$,
    for the \texttt{cos}, \texttt{Gs}, and \texttt{shell} windows, while the shaded regions denote the corresponding 16th--84th percentile ranges across the test set.
    For both radial samplings, the median emulator error remains at the percent level over most of the fitting range, with broadly comparable performance among the three window functions.
    The fractional error increases towards the largest separations, particularly near $r\simeq80\,h^{-1}{\rm Mpc}$, where $\xi(r)$ approaches zero and the fractional error becomes increasingly sensitive to small absolute prediction differences.
    }
    \label{fig:emulator_error}
\end{figure}

Figure~\ref{fig:emulator_error} shows the scale dependence of the emulator fractional error, $\epsilon(r)$, for the three window functions considered in this work.
The upper and lower panels correspond to the 7-bin and 10-bin radial configurations, respectively.
In each panel, the curves show the median error over the independent test cosmologies, while the shaded regions denote the corresponding 16th--84th percentile ranges across the test set.
For all three windows and both radial samplings, the median emulator error remains at the percent level over most of the fitting range.
The 7-bin and 10-bin configurations show broadly comparable interpolation accuracy, although the detailed scale dependence and the width of the error distribution vary between the different windows and radial samplings.

The fractional error increases towards the largest separations, particularly near $r\simeq80\,h^{-1}{\rm Mpc}$.
This behaviour is largely associated with the correlation function approaching zero on these scales, for which even a small absolute prediction difference can be strongly amplified when expressed as a fractional error.
The increase in $\epsilon(r)$ at large separations should therefore not be interpreted as a correspondingly large absolute emulator error.
Overall, the test-set results indicate that the GP emulator provides percent-level median accuracy over most of the fitting range for all three filtered statistics considered here.

Overall, this test indicates that the GP emulator provides sufficiently accurate interpolation for the filtered two-point correlation functions used in the subsequent likelihood analysis. 
Residual emulator uncertainties are further propagated into the parameter inference through the emulator covariance described below.

\subsection{Emulator Validation and Leave-One-Out Residual Covariance}
\label{subsec:LOO}
In this work, we adopt the leave-one-out (LOO) cross-validation method used in the CSST Emulator study \citep{Kun} to quantify the interpolation uncertainty of our emulator. In this procedure, one simulation is selected as the validation sample at a time, while the remaining simulations are used to train the emulator. By repeating this process for all cosmological models in the training set, we obtain the emulator prediction residuals across the sampled parameter space.

For the $i$-th validation cosmology, the residual vector is defined as
\begin{equation}
\Delta \mathbf{y}_i =
\mathbf{y}^{\rm sim}_i -
\mathbf{y}^{\rm emu}_i ,
\end{equation}
where $\mathbf{y}^{\rm sim}_i$ denotes the statistic measured from the simulation and $\mathbf{y}^{\rm emu}_i$ denotes the corresponding emulator prediction. For a joint analysis of multiple window statistics, $\mathbf{y}_i$ is defined as the concatenated data vector of all statistics entering the likelihood.

The ensemble of LOO residuals provides an empirical estimate of the emulator interpolation error within the training parameter domain. We construct the emulator covariance matrix from the sample covariance of these residual vectors,
\begin{equation}
\mathbf{C}_{\rm emu}
=
\frac{1}{N-1}
\sum_{i=1}^{N}
\left(
\Delta\mathbf{y}_i-\overline{\Delta\mathbf{y}}
\right)
\left(
\Delta\mathbf{y}_i-\overline{\Delta\mathbf{y}}
\right)^{\rm T},
\end{equation}
where
\begin{equation}
\overline{\Delta\mathbf{y}}
=
\frac{1}{N}
\sum_{i=1}^{N}
\Delta\mathbf{y}_i .
\label{eq:34}
\end{equation}
This covariance captures the correlated interpolation uncertainty of the emulator across different radial bins.

\begin{figure*}
    \centering
    \includegraphics[width=\textwidth]{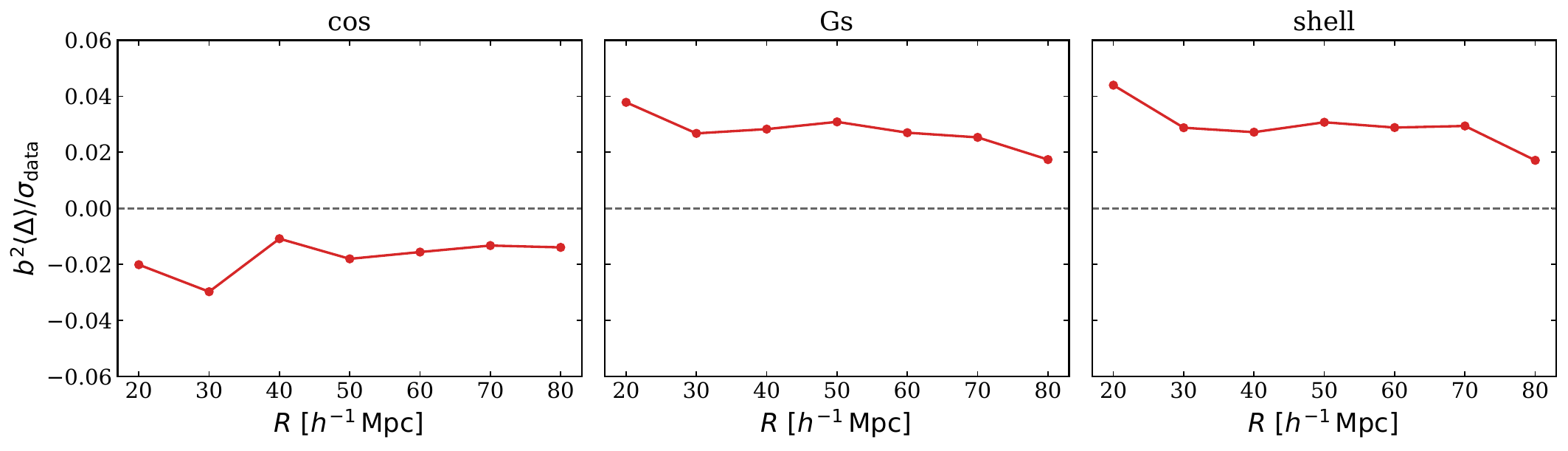}
    \caption{
    Signed mean emulator interpolation residuals obtained from the 129 leave-one-out (LOO) validations for $h=4\,h^{-1}{\rm Mpc}$, using seven radial sampling points over $20$--$80\,h^{-1}{\rm Mpc}$.
    From left to right, the panels correspond to the cosine, quasi-Gaussian shell, and finite-width shell windows, respectively.
    The residuals are defined as $\Delta\xi_W=\xi_{W,\rm sim}-\xi_{W,\rm emu}$ and normalized by the statistical standard deviation $\sigma_{{\rm data},W}$, with the factor $b^2$ accounting for the relative clustering amplitude between the Kun-based predictions and the Jiutian measurements.
    The dashed lines indicate zero residual.
    The maximum absolute normalized mean residual remains below $0.044$ for all three window statistics.
    }
    \label{fig:emu_mean_residual}
\end{figure*}

While the emulator covariance characterizes the scatter of the interpolation residuals around their mean, it does not directly assess possible systematic offsets in the emulator predictions.
To examine these offsets, we calculate the signed mean residuals defined in Eq.~\ref{eq:34} and compare them with the statistical uncertainties of the measured data vector.

Figure~\ref{fig:emu_mean_residual} shows the mean residuals normalized by the statistical standard deviations, $b^2\overline{\Delta\xi_W}/\sigma_{{\rm data},W}$, for the three window statistics with $h=4\,h^{-1}{\rm Mpc}$ and seven radial sampling points.
The factor $b^2$ accounts for the relative clustering amplitude between the Kun-based predictions and the Jiutian measurements.
The maximum absolute normalized mean residuals are approximately $0.028$, $0.038$, and $0.044$ for the cosine, quasi-Gaussian shell, and finite-width shell windows, respectively.
Thus, the mean interpolation offsets remain below $4.4\%$ of the statistical standard deviation throughout the tested fitting range.
These results indicate that the average emulator prediction offsets are small compared with the statistical uncertainties at the precision considered here.

\begin{figure*}
    \centering
    \includegraphics[width=\textwidth]{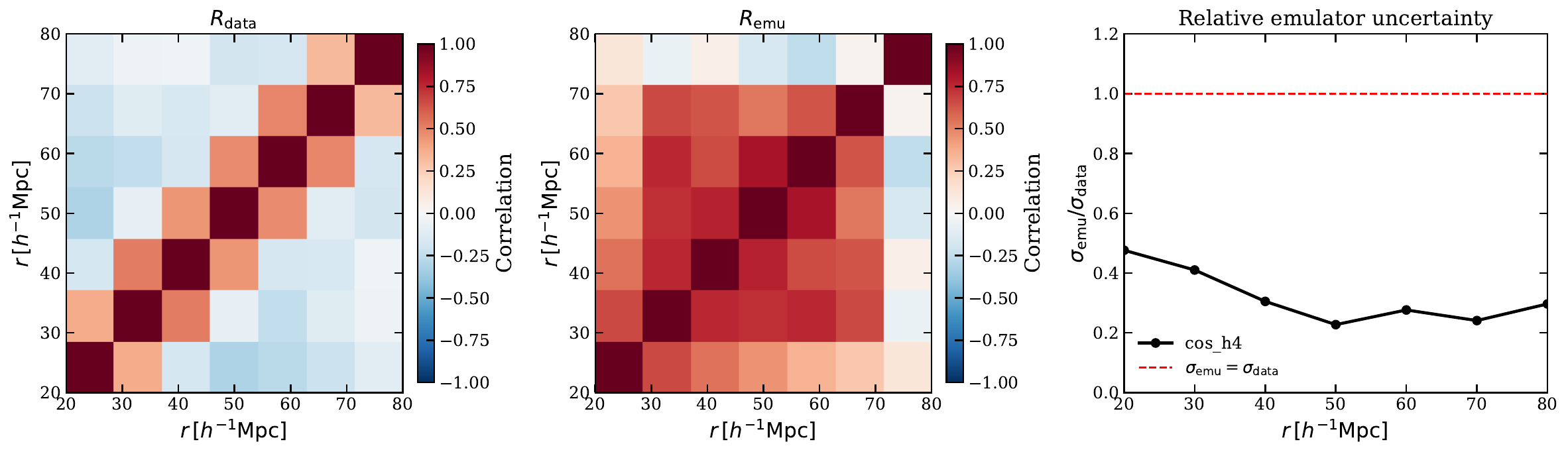}
    \caption{
    Diagnostic of the LOO emulator covariance for the \texttt{cos} window with $h=4\,h^{-1}{\rm Mpc}$. 
    The left and middle panels show the correlation matrices of the statistical data covariance, $R_{\rm data}$, and the emulator covariance estimated from the LOO residuals, $R_{\rm emu}$, respectively. 
    The pronounced off-diagonal structure of $R_{\rm emu}$ reflects the coherent nature of the GP interpolation residuals across radial bins.
    The right panel shows the ratio between the emulator interpolation uncertainty and the statistical data uncertainty, 
    $\sigma_{\rm emu}/\sigma_{\rm data}=\sqrt{C_{{\rm emu},ii}/C_{{\rm data},ii}}$. 
    The ratio remains below unity over the full fitting range, with a mean value of approximately $0.32$ and a maximum value of approximately $0.47$, indicating that the emulator uncertainty is subdominant compared with the statistical uncertainty. 
    Nevertheless, this contribution is included in the total likelihood covariance to obtain conservative parameter constraints.
    }
    \label{fig:loo_emucov}
\end{figure*}

Figure~\ref{fig:loo_emucov} illustrates the LOO emulator covariance diagnostic for the \texttt{cos} window with $h=4\,h^{-1}{\rm Mpc}$. 
The left and middle panels show the correlation matrices of the statistical data covariance and the emulator covariance, respectively. 
The emulator covariance exhibits a pronounced off-diagonal structure, indicating that the interpolation residuals are coherent across radial bins rather than independent bin-by-bin fluctuations. 
This is expected for a GP emulator of a smooth correlation-function vector: an interpolation mismatch in the overall amplitude or shape tends to affect a range of separations simultaneously. 
The right panel shows the ratio between the emulator interpolation uncertainty and the statistical data uncertainty,
\begin{equation}
\frac{\sigma_{\rm emu}}{\sigma_{\rm data}}
=
\sqrt{
\frac{C_{{\rm emu},ii}}
{C_{{\rm data},ii}}
}.
\end{equation}
For this representative case, the ratio remains below unity over the full fitting range, with a mean value of $\simeq 0.32$ and a maximum value of $\simeq 0.47$. This indicates that the emulator uncertainty is subdominant compared with the statistical uncertainty, but is not negligible.

In the cosmological likelihood analysis, we therefore include the emulator covariance in the total covariance matrix,
\begin{equation}
\mathbf{C}_{\rm tot}
=
\mathbf{C}_{\rm data}
+
\mathbf{C}_{\rm emu},
\label{eq:cov_total}
\end{equation}
where $\mathbf{C}_{\rm data}$ is estimated from non-overlapping subvolumes of the simulation box and rescaled according to the target survey volume. Adding $\mathbf{C}_{\rm emu}$ propagates the emulator interpolation uncertainty into the parameter constraints and avoids artificially tight confidence regions when the emulator error is non-negligible compared with the data covariance. Consequently, including the emulator covariance generally broadens the marginalized credible intervals of the cosmological parameters, providing more conservative estimates of the parameter uncertainties.

We emphasize that the LOO covariance characterizes interpolation errors only within the sampled cosmological parameter domain and provides an approximate empirical estimate of the interpolation covariance, since the LOO and final emulators are trained with different numbers of cosmological models. In the four-parameter analysis, the adopted prior $50<H_0<80\,{\rm km\,s^{-1}\,Mpc^{-1}}$ extends below the \textsc{Kun} training range $60\leq H_0\leq80\,{\rm km\,s^{-1}\,Mpc^{-1}}$. Predictions at $H_0<60\,{\rm km\,s^{-1}\,Mpc^{-1}}$ therefore rely on emulator extrapolation, whose accuracy is not directly established by the LOO interpolation tests and should be interpreted with caution. Since the main focus of this paper is the constraining power of the proposed filtered two-point statistics rather than the development of a new emulator methodology, we do not further optimize or compare alternative emulator architectures.

\section{Cosmological inference}
\label{sec:inference}
\subsection{Data vector, covariance matrix, and likelihood}
\label{subsec:data_cov_likelihood}

In this work, the emulator prediction is constructed from the \textsc{Kun} simulation suite, while the mock observation is measured from the independent \textsc{Jiutian} simulation. Because the two suites have different numerical realizations and tracer constructions, we do not interpret the amplitude parameter as a physical halo bias with respect to the dark-matter field. Instead, we use it as an effective factor that maps the emulator prediction to the mock clustering amplitude.

For a given filtered statistic, the model prediction is written as
\begin{equation}
    \xi_{W}^{\rm model}(R;\boldsymbol{\theta},b)
    =
    b^2\,
    \xi_{W}^{\rm Kun}(R;\boldsymbol{\theta}),
    \label{eq:bias_model}
\end{equation}
where $\xi_{W}^{\rm Kun}(R;\boldsymbol{\theta})$ is evaluated using the Gaussian Process emulator described in Section~\ref{subsec:gp_emulator} and $\boldsymbol{\theta}$ denotes the cosmological parameter vector varied in the inference. In the three-parameter analysis, we vary $\boldsymbol{\theta}=(\Omega_{\rm m},\sigma_8)$ and treat $b$ as an additional nuisance amplitude parameter. In the four-parameter analysis, we further allow $H_0$ to vary, so that $\boldsymbol{\theta}=(\Omega_{\rm m},H_0,\sigma_8)$.

The parameter $b$ therefore absorbs the residual amplitude differences between the tracer samples used in the \textsc{Kun} emulator and the \textsc{Jiutian} mock observation. Eq.~\ref{eq:bias_model} should be regarded as an effective matching model,
\begin{equation}
    \xi_{W}^{\rm Jiutian}
    \simeq
    b^2\,
    \xi_{W}^{\rm Kun,\,fiducial},
\end{equation}
rather than a direct model of the relation between halo and dark-matter correlation functions.

The data covariance is estimated from the $N_{\rm sub}=125$ non-overlapping subvolumes of side length $400\,h^{-1}{\rm Mpc}$ extracted from the \textsc{Jiutian-2G} simulation. For each filtered statistic, we first compute the covariance measured from these subvolumes,
\begin{equation}
    \mathbf{C}_{\rm sub}
    =
    \frac{1}{N_{\rm sub}-1}
    \sum_{i=1}^{N_{\rm sub}}
    \left(\mathbf{d}_i-\bar{\mathbf{d}}\right)
    \left(\mathbf{d}_i-\bar{\mathbf{d}}\right)^{\top},
    \label{eq:cov_sub}
\end{equation}
where $\mathbf{d}_i$ denotes the measurement from the $i$-th subvolume and $\bar{\mathbf{d}}$ is the mean over all subvolumes.

Since the covariance is estimated from subvolumes rather than from the target mock volume used in the likelihood analysis, we rescale it according to volume,
\begin{equation}
    \mathbf{C}_{\rm data} =
    \frac{V_{\rm sub}}{V_{\rm survey}}
    \mathbf{C}_{\rm sub},
\end{equation}
where $V_{\rm sub}$ is the volume of a single covariance sub-box and $V_{\rm survey}$ is taken to be the volume of a box of side length $1000\,h^{-1}\,{\rm Mpc}$, corresponding to the effective mock survey volume adopted in this work.

As described in Section~\ref{subsec:LOO}, the interpolation uncertainty of the emulator is included in the likelihood through the total covariance matrix defined in Eq.~\ref{eq:cov_total}. 

Since the data covariance is estimated from a finite number of subvolumes, its inverse provides a biased estimate of the true precision matrix. We use the Hartlap correction \citep{Hartlap2007} as an approximate finite-sample correction,
\begin{equation}
    \alpha_{\rm H}
    =
    \frac{N_{\rm s}-p-2}{N_{\rm s}-1},
\end{equation}
where $N_{\rm s}$ is the number of realizations used to estimate the covariance matrix, and $p$ is the number of bins of the data vector. 
In this work, we use $N_{\rm s}=125$ non-overlapping subvolumes. They are not strictly independent because they share the same parent simulation, an important limitation of the present covariance estimate.

To visualize the covariance structure more clearly, we present the corresponding correlation matrices rather than the raw covariance matrices. The correlation matrix is defined as
\begin{equation}
    \mathbf{R}_{ij} =
    \frac{\mathbf{C}_{ij}}
    {\sqrt{\mathbf{C}_{ii}\mathbf{C}_{jj}}},
\end{equation}
where $\mathbf{C}$ denotes the covariance matrix of interest.

For the joint analysis, the three filtered statistics are concatenated into a single data vector,
\begin{equation}
    \mathbf{d}
    =
    \left(
    \boldsymbol{\xi}_{\rm cos},
    \boldsymbol{\xi}_{\rm Gs},
    \boldsymbol{\xi}_{\rm shell}
    \right).
\end{equation}
The corresponding total covariance, defined in Eq.~\ref{eq:cov_total}, contains both the auto-covariances of the individual statistics and the cross-covariances between different filtered measurements. The emulator covariance contribution included in the total covariance is estimated from the LOO residuals.

\begin{figure}
    \centering
    \includegraphics[width=\columnwidth]{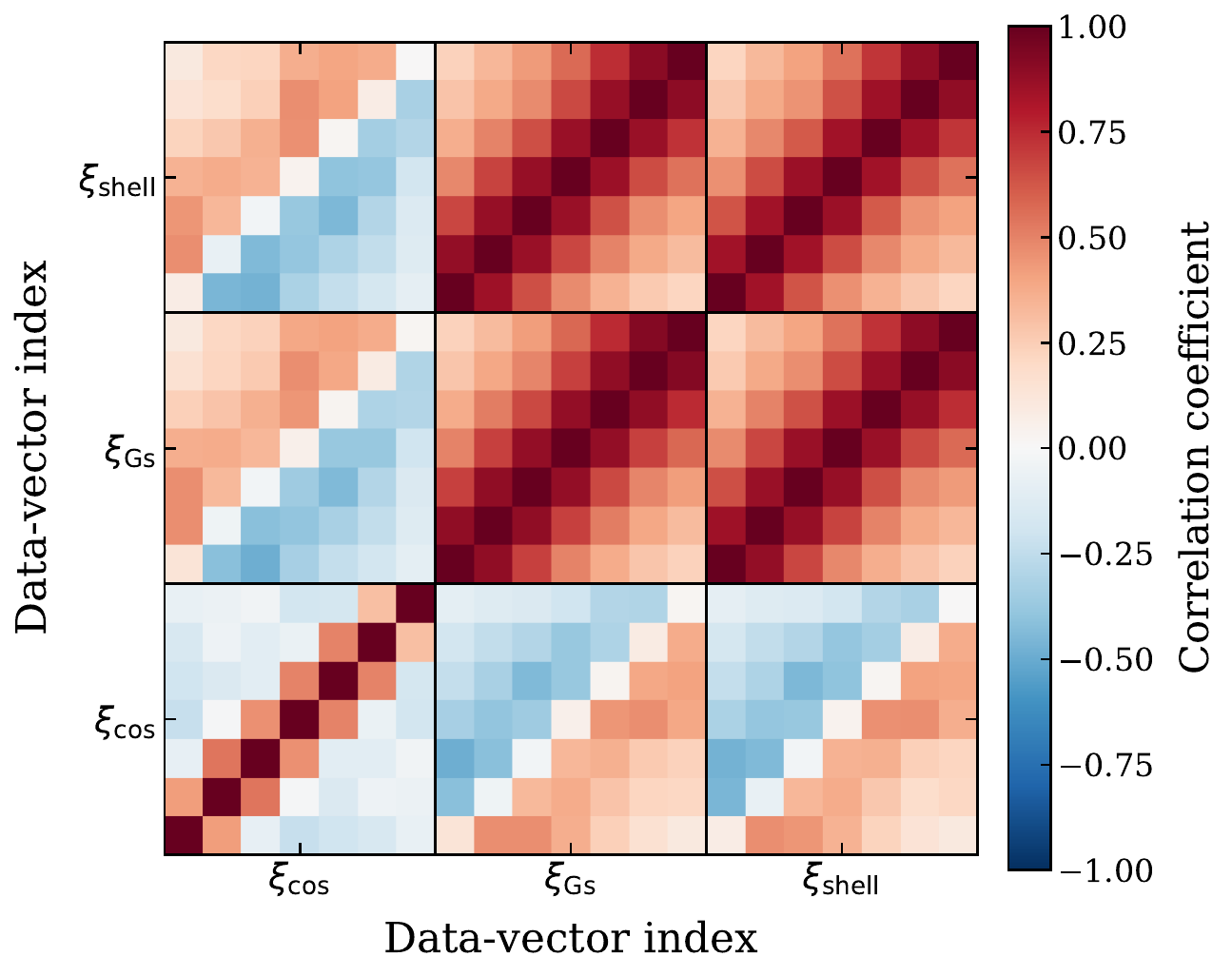}
    \caption{
    Correlation matrix of the total covariance constructed from $\xi_{\rm cos}$, $\xi_{\rm Gs}$, and $\xi_{\rm shell}$ with $h=4\,h^{-1}{\rm Mpc}$. The total covariance includes both the measurement covariance and the emulator covariance estimated from the LOO residuals. The diagonal blocks show the internal correlations of the individual statistics, whereas the off-diagonal blocks show the cross-correlations between different windows. The strong correlation between $\xi_{\rm Gs}$ and $\xi_{\rm shell}$ is consistent with their similar Fourier-space responses, while the distinct correlation pattern involving $\xi_{\rm cos}$ reflects its different oscillatory weighting of Fourier modes.
    }
    \label{fig:cov_joint_window}
\end{figure}

Figure~\ref{fig:cov_joint_window} shows the correlation matrix of the final total covariance constructed for the joint analysis of $\xi_{\rm cos}$, $\xi_{\rm Gs}$, and $\xi_{\rm shell}$ with $h=4\,h^{-1}{\rm Mpc}$. The three diagonal blocks describe the scale-dependent internal correlations of the individual statistics. In particular, neighbouring radial bins are generally strongly correlated, while more widely separated bins can exhibit weaker correlations or anticorrelations. The off-diagonal blocks quantify the cross-correlations between different filtered measurements. The clear block structure and the absence of pathological features indicate that the combined covariance matrix is suitable for use in the joint likelihood analysis.

The correlation pattern can also be understood from the Fourier-space responses of the three windows. The quasi-Gaussian shell window, $\hat{W}_{\rm Gs}$, and the finite-width shell window, $\hat{W}_{\rm shell}$, both contain related combinations of $\sin(kR)/(kR)$-like and $\cos(kR)$ contributions modulated by smoothing terms. They therefore weight substantially overlapping ranges of Fourier modes in a similar manner, which explains the strong correlation between $\xi_{\rm Gs}$ and $\xi_{\rm shell}$. By contrast, the cosine window is dominated by a damped $\cos(kR)$ kernel and applies a distinct oscillatory weighting to the power spectrum. Although $\xi_{\rm cos}$ remains correlated with the other statistics because all three are measured from the same underlying density field, its different Fourier-mode response allows it to retain information that is not fully captured by $\xi_{\rm Gs}$ or $\xi_{\rm shell}$. Motivated by this complementarity, we adopt the combination of $\xi_{\rm Gs}$, $\xi_{\rm cos}$, and $\xi_{\rm shell}$ as our primary joint observable.

Assuming a Gaussian likelihood, the log-likelihood function is written as
\begin{equation}
    -2\ln \mathcal{L} =
    (\mathbf{d}-\mathbf{m})^{\top}
    (\alpha_{\rm H}\mathbf{C}_{\rm tot}^{-1})
    (\mathbf{d}-\mathbf{m}),
\end{equation}
up to an additive normalization constant. Here $\mathbf{d}$ denotes the measured data vector and $\mathbf{m}$ the corresponding emulator prediction. For the single-window case, these vectors correspond to $\mathbf{d}_W$ and $\mathbf{m}_W$, while for the joint analysis they denote the concatenated forms of the adopted filtered statistics.

This construction provides a unified inference framework in which both the measurement uncertainty and the emulator interpolation uncertainty are incorporated consistently.

\subsection{Cosmological constraints from individual and joint windows}
\label{subsec:constraints_windows}

In this section, we present the cosmological constraints obtained from different filtered two-point correlation statistics. We also show the results from the combined data vectors, $\xi_{\rm cos}+\xi_{\rm Gs}$ and $\xi_{\rm cos}+\xi_{\rm Gs}+\xi_{\rm shell}$, in order to compare their constraining power with that of the individual windows. All measurements are performed in the separation range $20$--$80\,h^{-1}{\rm Mpc}$. We consider two smoothing scales, $h=4\,h^{-1}{\rm Mpc}$ and $h=8\,h^{-1}{\rm Mpc}$, and use two choices of radial sampling, corresponding to 7-point and 10-point data vectors. In the main text, we focus on the constraints on $\{b,\Omega_{\rm m},\sigma_8\}$. The extended results obtained by further including $H_0$ as a free parameter are presented in Appendix~\ref{app:four_parameter_results}. 

\begin{figure*}
    \centering
    \begin{minipage}{0.49\textwidth}
        \centering
        \includegraphics[width=\textwidth]{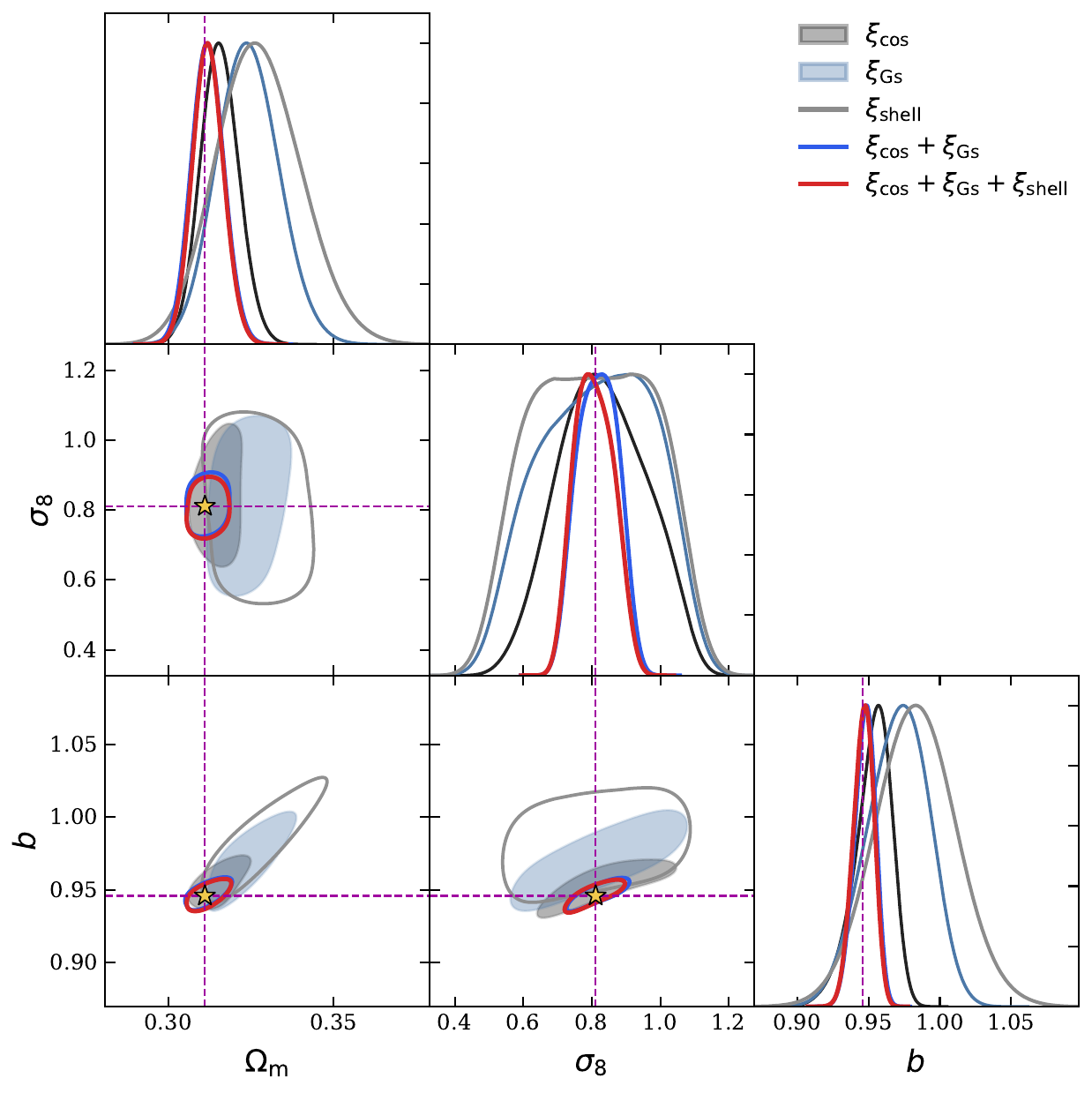}
        \par\vspace{0.3em}
        {\small (a) $h=8\,h^{-1}\,{\rm Mpc}$, 7-point, 3D constraints}
    \end{minipage}
    \hfill
    \begin{minipage}{0.49\textwidth}
        \centering
        \includegraphics[width=\textwidth]{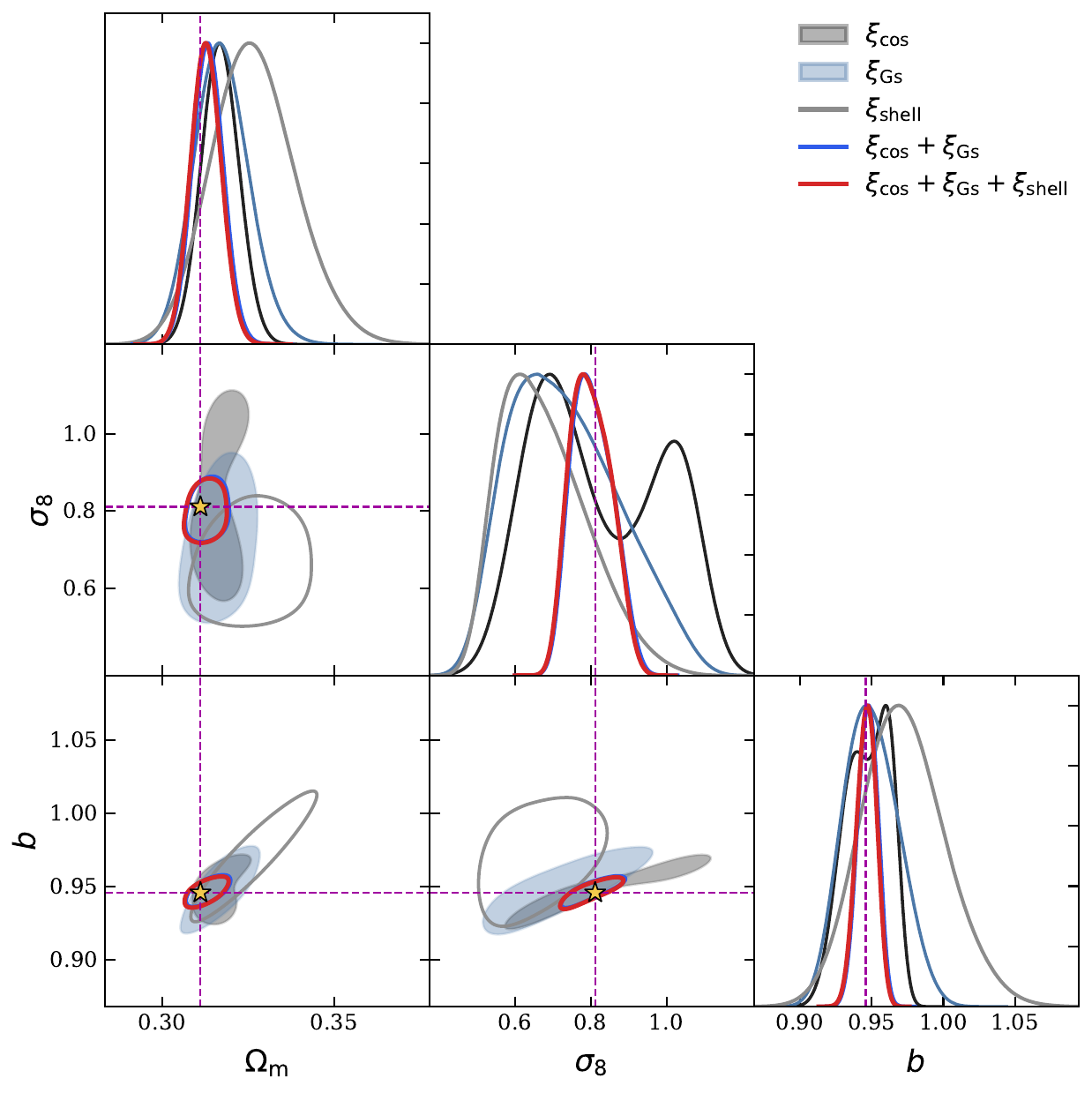}
        \par\vspace{0.3em}
        {\small (b) $h=8\,h^{-1}\,{\rm Mpc}$, 10-point, 3D constraints}
    \end{minipage}
    \caption{
    Three-parameter constraints on $\Omega_m$, $\sigma_8$, and $b$ for the case $h=8\,h^{-1}\,{\rm Mpc}$. The left and right panels correspond to the 7-point and 10-point data vectors, respectively.
    }
    \label{fig:h8_3d}
\end{figure*}

Figures~\ref{fig:h4_3d} and~\ref{fig:h8_3d} show the one-sigma posterior contours of the three-parameter constraints from the individual windows and their joint data vectors for $h=4\,h^{-1}{\rm Mpc}$ and $h=8\,h^{-1}{\rm Mpc}$, respectively. In each figure, the left and right panels correspond to seven and ten radial sampling points per window. The results are summarized in Fig.~\ref{fig:h4_three_params} to allow a direct comparison among the different window choices and data-vector configurations. We note that the parameter $b$ is treated only as an effective amplitude parameter in the likelihood analysis. Its fitted value can therefore vary with the adopted smoothing scale and window configuration, and the interpretation of this variation is not  the focus of the present work.

Across both smoothing scales and radial samplings, the cosine
and quasi-Gaussian shell statistics generally yield tighter constraints
than the finite-width shell statistic when used individually,
while combining the windows further improves the constraints.

Both the two-window and three-window combinations yield posterior
central values close to the fiducial values of $\Omega_{\rm m}$
and $\sigma_8$ across all four smoothing-scale and radial-sampling
configurations (Fig.~\ref{fig:h4_three_params}). Notably, the
two-window combination $\xi_{\rm cos}+\xi_{\rm Gs}$ already
provides tight constraints, consistent with the complementary
responses of these two statistics. The interpretation of these
joint constraints is discussed in Section~\ref{sec:discussion}.

\begin{figure*}
    \centering
    \begin{minipage}{0.49\textwidth}
        \centering
        \includegraphics[width=\textwidth]{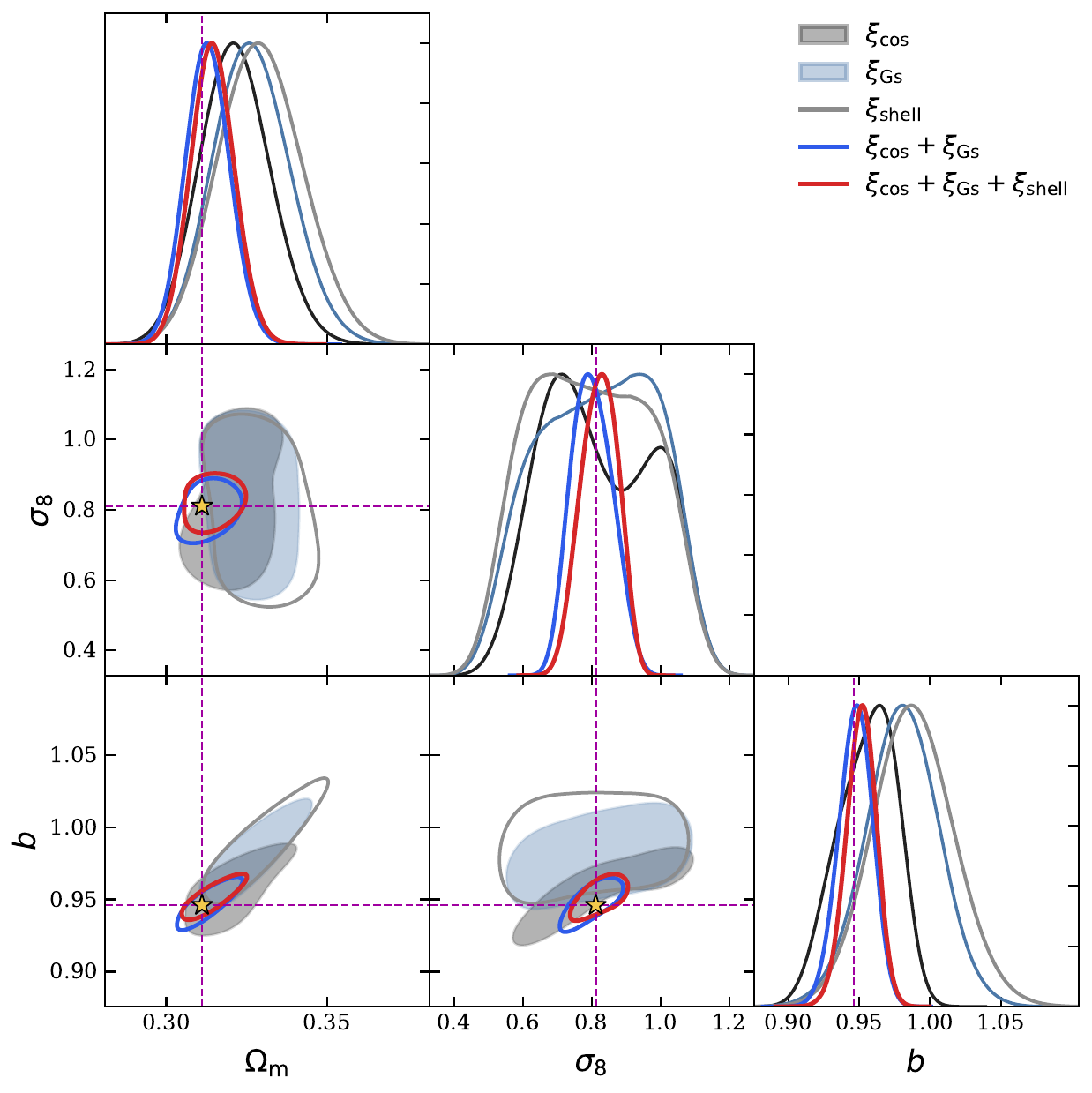}
        \par\vspace{0.3em}
        {\small (a) $h=4\,h^{-1}\,{\rm Mpc}$, 7-point, 3D constraints}
    \end{minipage}
    \hfill
    \begin{minipage}{0.49\textwidth}
        \centering
        \includegraphics[width=\textwidth]{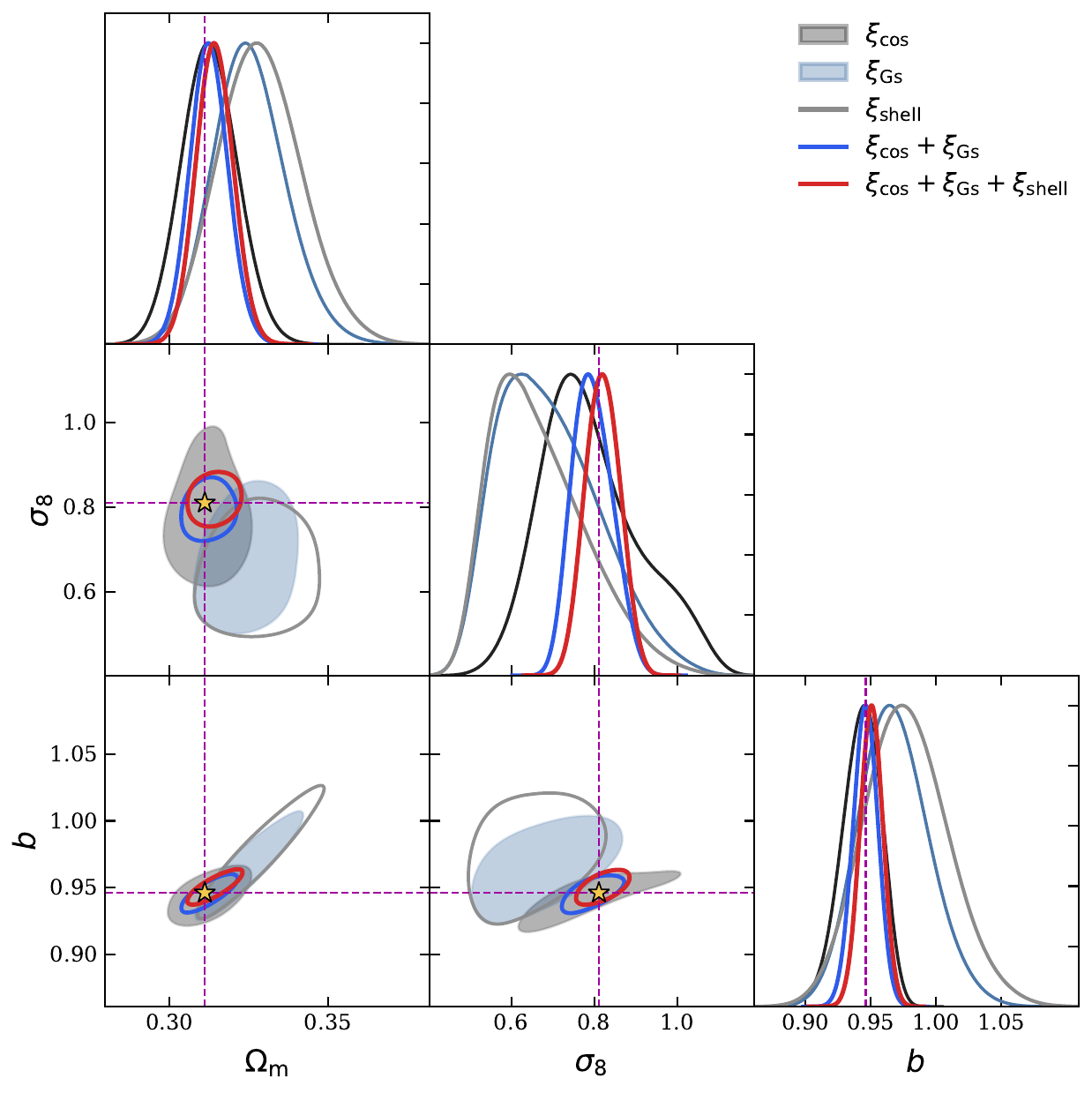}
        \par\vspace{0.3em}
        {\small (b) $h=4\,h^{-1}\,{\rm Mpc}$, 10-point, 3D constraints}
    \end{minipage}
    \caption{
    Three-parameter constraints on $\Omega_m$, $\sigma_8$, and $b$ obtained from the filtered two-point correlation functions over the range $20$--$80\,h^{-1}\,{\rm Mpc}$ for the case $h=4\,h^{-1}\,{\rm Mpc}$. The contours compare the results from the individual windows (\texttt{cos}, \texttt{Gs}, and \texttt{shell}) with those from the combined statistics (\texttt{cos+Gs} and \texttt{cos+Gs+shell}). The left and right panels correspond to the 7-point and 10-point data vectors, respectively.
    }
    \label{fig:h4_3d}
\end{figure*}

\subsection{Impact of the smoothing scale}
\label{subsec:discussion_smoothing}

\begin{figure*}
    \centering
    \includegraphics[width=0.95\textwidth]{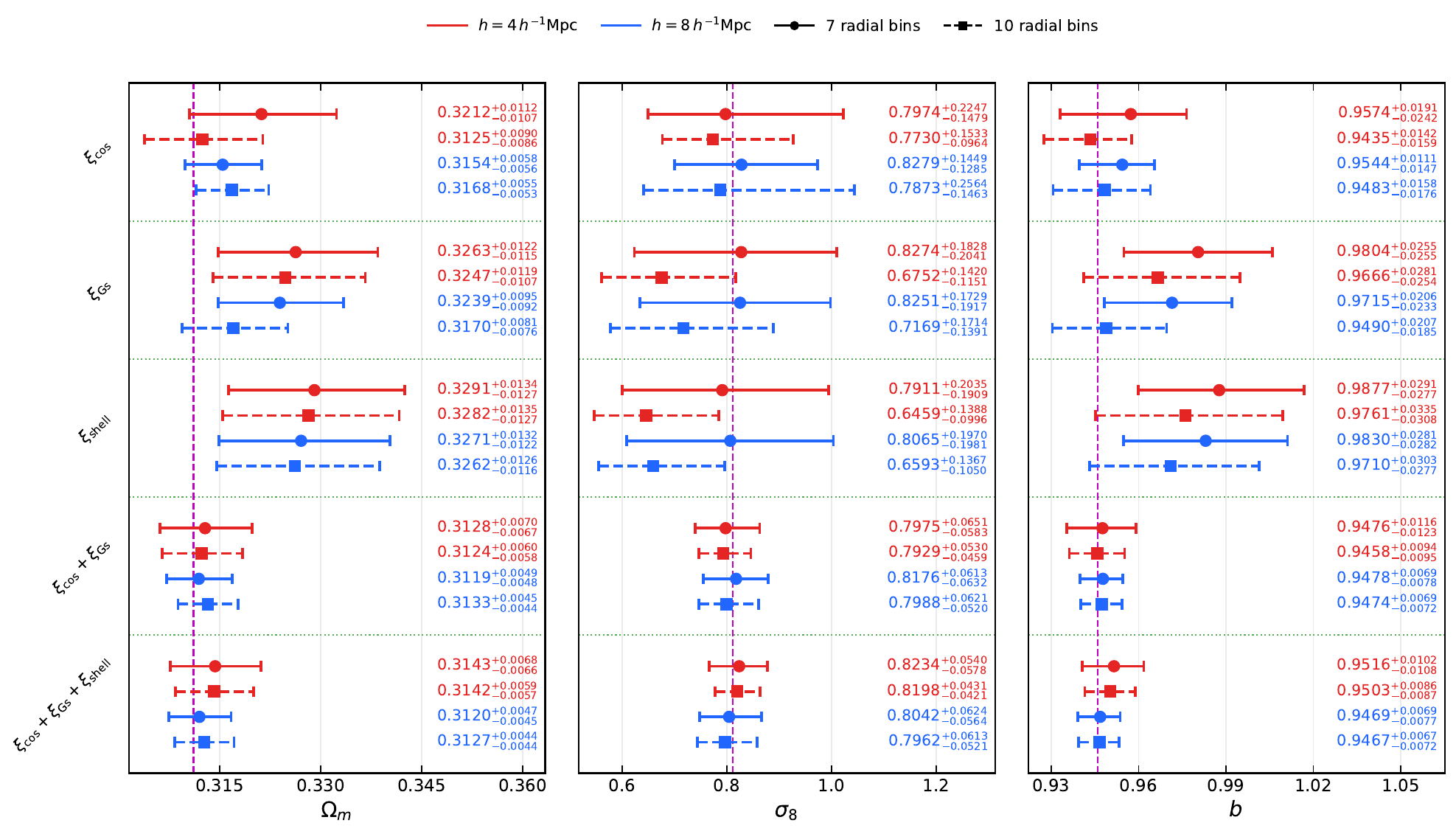}
    \caption{Parameter constraints for $h=4\,h^{-1}\,\mathrm{Mpc}$ (red) and $h=8\,h^{-1}\,\mathrm{Mpc}$ (blue) using the three-parameter model. The points and error bars show the results from the \texttt{cos}, \texttt{Gs}, and \texttt{shell} windows, as well as their combined constraints. The solid and dashed lines correspond to the 7-point and 10-point measurements, respectively. The vertical reference line marks the fiducial cosmological value.}
    \label{fig:h4_three_params}
\end{figure*}

The results in Figs~\ref{fig:h4_3d}, \ref{fig:h8_3d}, and \ref{fig:h4_three_params} show that the smoothing scale affects the inferred cosmological constraints. We first compare $h=4\,h^{-1}{\rm Mpc}$ and $h=8\,h^{-1}{\rm Mpc}$ at fixed radial sampling. All percentage changes quoted below refer to the widths of the marginalized 68\% credible intervals.

Taking the cosine window as an individual-window example, increasing the smoothing scale from $h=4$ to $8\,h^{-1}{\rm Mpc}$ reduces the $\Omega_{\rm m}$ interval
 width by approximately $48\%$ and $39\%$ for the 7-point and 10-point configurations, respectively. The response of the $\sigma_8$ constraint depends on the radial sampling: its interval becomes approximately $27\%$ narrower for seven points but $61\%$ wider for ten points. Thus, the effect of smoothing is not uniform across parameters and sampling configurations.

For the two-window combination $\xi_{\rm cos}+\xi_{\rm Gs}$, increasing $h$ from $4$ to $8\,h^{-1}{\rm Mpc}$ reduces the $\Omega_{\rm m}$ interval width by approximately $29\%$ and $25\%$ for seven and ten points, respectively. The corresponding $\sigma_8$ intervals are nearly unchanged for seven points and approximately $15\%$ wider for ten points. For the full $\xi_{\rm cos}+\xi_{\rm Gs}+\xi_{\rm shell}$ combination, the $\Omega_{\rm m}$ intervals become approximately $31\%$ and $24\%$ narrower, whereas the $\sigma_8$ intervals become approximately $6\%$ and $33\%$ wider, respectively. For both joint combinations, the larger smoothing scale therefore improves the $\Omega_{\rm m}$ constraint without providing a corresponding improvement in $\sigma_8$. The interpretation of this parameter-dependent behaviour is discussed in Section~\ref{sec:discussion}.

Importantly, the main conclusion regarding the combination of different windows does not depend on the smoothing scale. For both $h=4\,h^{-1}{\rm Mpc}$ and $h=8\,h^{-1}{\rm Mpc}$, the combined statistics give tighter constraints than the individual windows. The improvement from $\xi_{\rm cos}+\xi_{\rm Gs}$ and $\xi_{\rm cos}+\xi_{\rm Gs}+\xi_{\rm shell}$ is visible in both cases, indicating that the complementary information carried by different window functions is not specific to a single smoothing scale.

The choice of radial sampling also affects the inferred constraints. We compare 7-point and 10-point measurements over the same fitting range, $20$--$80\,h^{-1}{\rm Mpc}$, at fixed smoothing scale. For $h=4\,h^{-1}{\rm Mpc}$, increasing the number of radial points from seven to ten reduces the $\Omega_{\rm m}$ and $\sigma_8$ interval widths by approximately $14\%$ and $20\%$, respectively, for $\xi_{\rm cos}+\xi_{\rm Gs}$, and by approximately $13\%$ and $24\%$ for the full three-window combination. For $h=8\,h^{-1}{\rm Mpc}$, the corresponding reductions are smaller: approximately $8\%$ for both parameters in the two-window analysis, and approximately $4\%$ and $5\%$ for $\Omega_{\rm m}$ and $\sigma_8$ in the three-window analysis. Adding radial sampling therefore provides additional, but more modest, improvements for the joint statistics at the larger smoothing scale.

The cosine window alone shows a similar reduction in the benefit of more sampling for $\Omega_{\rm m}$, with the interval narrowing by approximately $20\%$ at $h=4$ but only $5\%$ at $h=8\,h^{-1}{\rm Mpc}$. Its $\sigma_8$ interval narrows by approximately $33\%$ at $h=4$ but broadens by approximately $47\%$ at $h=8\,h^{-1}{\rm Mpc}$, showing that more sampling does not improve every individual-window constraint. The smaller gains for the joint statistics at $h=8\,h^{-1}{\rm Mpc}$ may be associated with stronger correlations between nearby radial measurements under broader smoothing, which can limit the additional independent information retained by more sampling. This possibility is discussed further in Section~\ref{sec:discussion}.

Nevertheless, the main conclusions of this work are unchanged by the choice of radial sampling. In both the 7-point and 10-point cases, the combined-window constraints are tighter than those obtained from the individual windows, and the relative performance of the different window functions remains broadly similar. The number of sampled radial points affects the detailed tightness and realization-dependent posterior location, but is not the main driver of the window-comparison results.

\subsection{Impact of the window function}
\label{subsec:discussion_window}

As demonstrated in Figs~\ref{fig:h4_3d}, \ref{fig:h8_3d}, and \ref{fig:h4_three_params}, the cosmological constraints exhibit a clear dependence on the adopted window function, which constitutes one of the central findings of this study. Compared with $\xi_{\rm shell}$, $\xi_{\rm Gs}$ and $\xi_{\rm cos}$ generally provide tighter cosmological constraints under the same analysis settings. Among the three individual windows, $\xi_{\rm cos}$ gives the most competitive constraints in this study.

Motivated by this complementarity, we first combine $\xi_{\rm cos}$ and $\xi_{\rm Gs}$ in the likelihood analysis. This joint constraint is tighter than those obtained from either of the two individual windows, showing that the two statistics contain non-identical information. Adding $\xi_{\rm shell}$ provides a further, although relatively modest, improvement over the two-window combination. For example, for $h=4\,h^{-1}{\rm Mpc}$ with seven radial points per window, the full $\xi_{\rm cos}+\xi_{\rm Gs}+\xi_{\rm shell}$ combination reduces the widths of the marginalized 68\% credible intervals of $\Omega_{\rm m}$ and $\sigma_8$ by approximately $2\%$ and $9\%$, respectively, relative to $\xi_{\rm cos}+\xi_{\rm Gs}$.

Relative to $\xi_{\rm shell}$, the $\xi_{\rm cos}+\xi_{\rm Gs}$ combination yields approximately $48$--$63\%$ tighter constraints on $\Omega_{\rm m}$ and $53$--$69\%$ tighter constraints on $\sigma_8$ across the smoothing scales and radial samplings considered here. The full $\xi_{\rm cos}+\xi_{\rm Gs}+\xi_{\rm shell}$ combination gives approximately $49$--$64\%$ tighter constraints on $\Omega_{\rm m}$ and $53$--$72\%$ tighter constraints on $\sigma_8$. These percentages are calculated from the reductions in the widths of the marginalized 68\% credible intervals.

We further tested an extended four-parameter model in which $H_0$ is varied in addition to $\{b,\Omega_{\rm m},\sigma_8\}$. The additional freedom broadens the posterior contours and enhances parameter degeneracies, most notably the anticorrelation between $\Omega_{\rm m}$ and $H_0$. Some shifts of the posterior centres persist, with larger $\Omega_{\rm m}$ generally corresponding to smaller $H_0$; these shifts should be distinguished from the broadening of the credible intervals. The joint-window combinations nevertheless continue to provide tighter constraints than the individual shell statistic in the configurations considered. Quantitatively, relative to $\xi_{\rm shell}$, the $\xi_{\rm cos}+\xi_{\rm Gs}$ combination yields approximately $50$--$73\%$, $58$--$78\%$, and $47$--$66\%$ tighter constraints on $\Omega_{\rm m}$, $H_0$, and $\sigma_8$, respectively, across the four smoothing-scale and radial sampling configurations. The full $\xi_{\rm cos}+\xi_{\rm Gs}+\xi_{\rm shell}$ combination yields approximately $57$--$74\%$, $65$--$78\%$, and $48$--$70\%$ tighter constraints on the same parameters, respectively.

\section{Discussion and Conclusions}
\label{sec:discussion}
\label{sec:conclusions}

Building on the ideas underlying the \textsc{Hermes} algorithm, we investigate how the choice and combination of radial windows affect cosmological parameter constraints from the real-space two-point correlation function. In addition to the conventional finite-width shell window, which yields the standard binned 2PCF denoted here by $\xi_{\rm shell}$, we construct a quasi-Gaussian shell window and a cosine-based window, and compare the resulting statistics, individually and in combination, with the conventional shell statistic. Within the \textsc{Hermes} framework, the standard binned two-point correlation function can be regarded as one member of a broader family of filtered two-point statistics. The choice and combination of radial windows can therefore be viewed as an additional degree of freedom in the design of statistical methods for constraining cosmological parameters from a single finite catalogue.

The differences in constraining power are consistent with the Fourier-space properties of the windows introduced in Section~\ref{subsec:filtered_2pcf}. The infinitesimally thin shell has the familiar response $\sin(kR)/(kR)$, while finite radial averaging produces the conventional shell statistic $\xi_{\rm shell}$. The quasi-Gaussian shell window modifies this shell-like weighting by introducing a Gaussian-type radial profile. The similarity between the two constructions is consistent with the strong correlation between $\xi_{\rm Gs}$ and $\xi_{\rm shell}$ shown in Fig.~\ref{fig:cov_joint_window}. Both windows contain contributions related to $\sin(kR)/(kR)$ and $\cos(kR)$, although their high-$k$ attenuation differs: the finite-width shell suppresses rapidly varying modes through radial averaging, whereas the quasi-Gaussian shell window introduces explicit Gaussian damping. The $\xi_{\rm cos}$ window adopts a more distinct construction: it is built directly from an oscillatory $\cos(kR)$ factor together with Gaussian smoothing. Since it does not contain the same explicit $1/(kR)$ factor, it weights the Fourier modes differently from the shell-like windows. These differences affect both the parameter responses retained in the finite data vectors and their covariance structures, and therefore the tightness and orientation of the posterior contours. This complementary weighting helps explain why including the cosine statistic improves the joint cosmological constraints within the adopted finite sampling scheme.

A main finding of this work is that the joint analysis of multiple radial windows yields tighter cosmological constraints than the individual-window analyses across all smoothing scales and radial-sampling configurations examined here. Our three-parameter results show that the $\xi_{\rm cos}+\xi_{\rm Gs}$ combination already achieves much of the constraining power of the full three-window combination, while adding $\xi_{\rm shell}$ provides a relatively modest further improvement. This is consistent with the preceding discussion: the finite-width shell and quasi-Gaussian shell windows have similar Fourier-space responses, and their strong correlation in Fig.~\ref{fig:cov_joint_window} also supports the interpretation. We emphasize, however, that we do not claim to obtain information beyond that contained in the full two-point correlation function. Rather, by exploiting the complementary scale weightings, parameter sensitivities, and noise responses of different windows, the method provides a way to extract the available cosmological information more effectively from a finite catalogue with limited radial sampling.

The dependence on smoothing scale illustrates a balance between retaining scale-dependent information and suppressing fluctuations. For the joint statistics, increasing $h$ from $4$ to $8\,h^{-1}{\rm Mpc}$ tightens the $\Omega_{\rm m}$ constraints, whereas the $\sigma_8$ constraints remain similar or become broader, particularly for the ten-point measurements. Increasing $h$ strengthens the high-$k$ damping of the cosine and quasi-Gaussian shell windows and changes both the scale weighting of the signal and its covariance. At fixed radial sampling, broader windows can also increase the overlap between the effective radial weightings of neighbouring measurements, making their responses more similar. Together with the suppression of scale-dependent features, this may limit the independent information available for constraining $\sigma_8$ within the finite data vector and contribute to the broader marginalized intervals. At the same time, the altered weighting of parameter-sensitive scales and their covariance can favour the determination of $\Omega_{\rm m}$ within the adopted finite data vectors. Thus, stronger smoothing need not improve all parameter constraints simultaneously. Moreover, the same numerical value of $h$ does not imply an identical effective bandwidth for the three window families, because their configuration- and Fourier-space profiles differ. We therefore use $h$ according to the definitions of the individual windows in Section~\ref{subsec:filtered_2pcf}, rather than imposing an exact match of their effective smoothing scales.

The radial-sampling comparison further shows that increasing the number of measurements does not translate into a proportional improvement in the constraints. For both joint combinations, moving from seven to ten radial points improves the constraints, but the gains are smaller at $h=8\,h^{-1}{\rm Mpc}$ than at $h=4\,h^{-1}{\rm Mpc}$. A plausible explanation is that broader windows make nearby radial measurements more similar, so additional sampling provides less information beyond that already retained by the existing measurements. The benefit of a new radial point depends on its parameter response after accounting for its correlations with the rest of the data vector, rather than on the point count alone. This interpretation is consistent with the reduced gains at larger $h$, although the posterior widths alone do not establish correlations as their sole cause. The results therefore motivate considering the smoothing width and radial sampling together when constructing a finite clustering statistic.

The parameter-recovery results further illustrate the role of degeneracies in the adopted inference framework. With $H_0$ fixed, the joint-window analyses yield constraints consistent with the fiducial values of $\Omega_{\rm m}$ and $\sigma_8$. When $H_0$ is allowed to vary, the posteriors generally broaden and residual offsets remain. The tendency towards larger $\Omega_{\rm m}$ and smaller $H_0$ follows the anticorrelation between these parameters, consistent with their effects on the scale dependence of the clustering signal partially compensating one another. This suggests that the real-space two-point measurements from a single catalogue at $z=0.5$, with finite radial sampling over $20$--$80\,h^{-1}{\rm Mpc}$, may provide insufficient independent leverage to fully disentangle $\Omega_{\rm m}$, $H_0$, $\sigma_8$, and the effective amplitude parameter $b$ simultaneously. The additional freedom therefore makes parameter recovery more sensitive to the available scale information and the adopted fitting configuration. Combining radial windows improves the precision relative to the conventional shell statistic, but does not fully break these degeneracies or ensure uniform recovery in the enlarged parameter space. The four-parameter results should also be interpreted within the emulator-extrapolation limitations described in Section~\ref{subsec:LOO} and Appendix~\ref{app:four_parameter_results}.

Within the algorithmic and conceptual framework of \textsc{Hermes}, we have introduced radial-window statistics for real-space clustering and shown that combining measurements with different windows can improve cosmological parameter constraints in the configurations examined here. These results motivate applications to observational data from galaxy surveys such as DESI, Euclid, the Chinese Space Station Telescope (CSST), and the Roman High-Latitude Wide-Area Survey (HLWAS) \citep{DESI2024V_FS,Euclid2025Overview,CSST,sanderson2026near-735}, with appropriate treatment of survey geometry, selection functions, and observational systematics. Building on the same approach, we are developing axisymmetric windows defined relative to the line of sight for direct analyses of redshift-space clustering. 
Appropriate choices of window functions enable the direct calculation of multipoles and higher-order correlation functions, including the three-point and four-point correlation functions. Suitable window functions can also be used in methods for reconstructing real-space clustering from redshift space observations.
These extensions illustrate the broader potential of treating window functions as flexible components of clustering statistics for survey analyses. Overall, our results show that radial-window selection and combination provide an additional degree of freedom in the design of clustering statistics, enabling more effective extraction of cosmological information from finite catalogues with limited radial sampling and motivating further development for current and future galaxy surveys.

\section*{Acknowledgements}

FLL is supported by the NSFC Key Program through grant 12533002 and the Major Program of the National Natural Science Foundation of China (NSFC) through grant 12595314. ZWS is supported by the National SKA Program of China (grant Nos. 2025SKA0150100 and 2025SKA0150104), the NSFC through grant 12173102, and the China Manned Space Program through grant CMS-CSST-2025-A10. XDL is supported by the NSFC through grant 12373005, and the China Manned Space Program with grant no CMS-CSST-2025-A02.

We wish to acknowledge the Beijing Super Cloud Center (BSCC) and Beijing Beilong Super Cloud Computing Co., Ltd (http://www.blsc.cn/) for providing HPC resources that have significantly contributed to the research results presented in this paper.

\section*{Data Availability}

The simulation products and derived measurements underlying this article are subject to the access policies of the \textsc{Kun} and \textsc{Jiutian} collaborations. The filtered correlation-function measurements, covariance products, and analysis material used to reproduce the figures will be shared by the authors upon reasonable request, subject to those policies. Repository and persistent-identifier information will be added before publication if the analysis products are released publicly.



\bibliographystyle{mnras}
\bibliography{CF_VariousWindow}





\clearpage
\onecolumn
\appendix

\section{Four-parameter constraints}
\label{app:four_parameter_results}

Here we test whether the comparison among radial windows remains stable when the background expansion rate is allowed to vary. We therefore extend the parameter vector to $\{\Omega_{\rm m},H_0,\sigma_8,b\}$ and otherwise retain the likelihood, fitting range, emulator-error treatment, and full auto- and cross-covariance model used in Section~\ref{sec:inference}. As in the main analysis, we consider $h=4$ and $8\,h^{-1}\,{\rm Mpc}$ and data vectors with 7 and 10 radial sampling points over $20$--$80\,h^{-1}\,{\rm Mpc}$. For the four-parameter results, we adopt a uniform prior $50<H_0<80\,{\rm km\,s^{-1}\,Mpc^{-1}}$. The portion with $H_0<60\,{\rm km\,s^{-1}\,Mpc^{-1}}$ lies outside the \textsc{Kun} training range and is based on emulator extrapolation rather than validated interpolation.

\begin{figure*}
    \centering
    \begin{minipage}{0.49\textwidth}
        \centering
        \includegraphics[width=\textwidth]{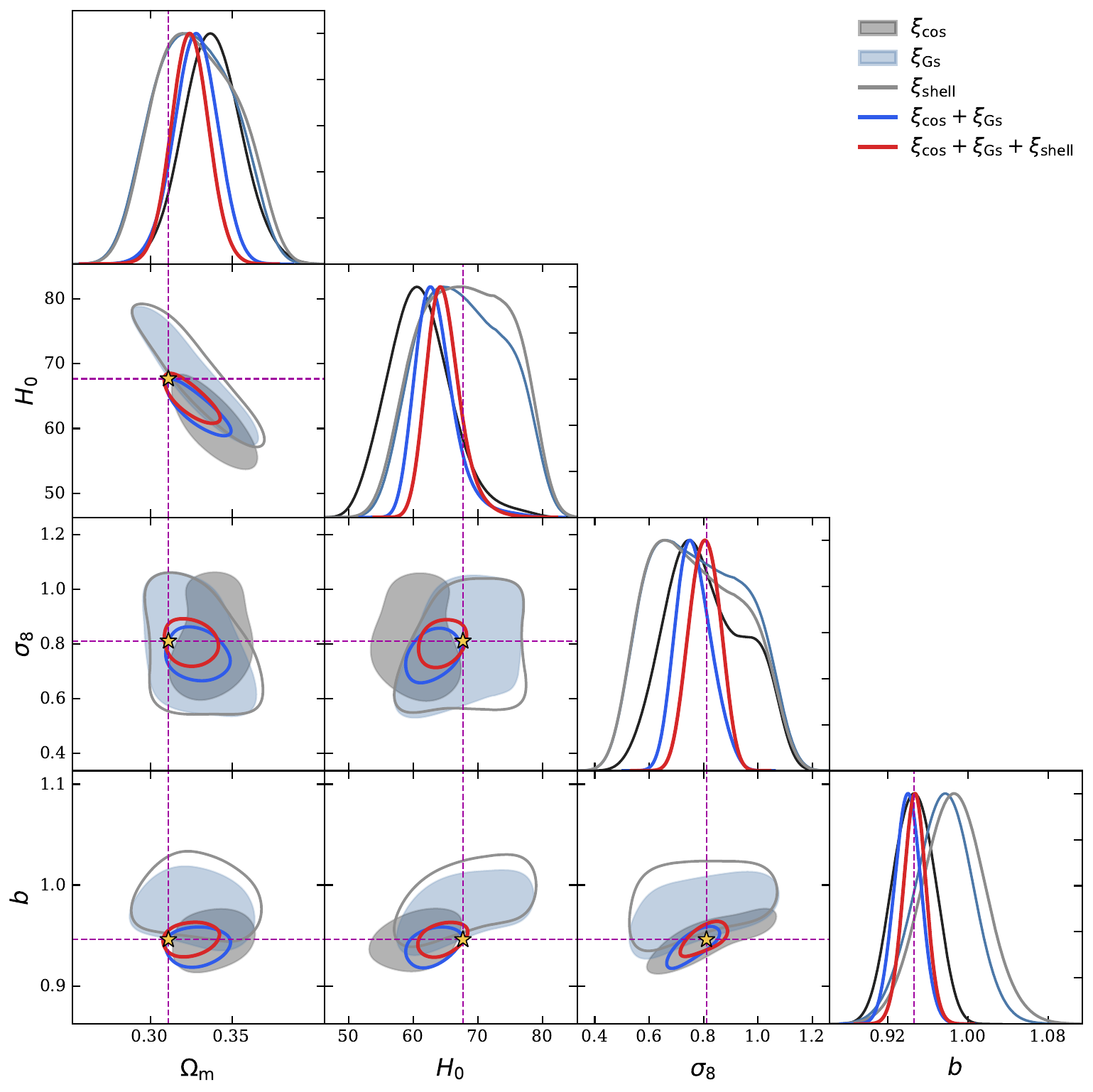}
        \par\vspace{0.3em}
        {\small (a) $h=4\,h^{-1}\,{\rm Mpc}$, 7-point, 4D constraints}
    \end{minipage}
    \hfill
    \begin{minipage}{0.49\textwidth}
        \centering
        \includegraphics[width=\textwidth]{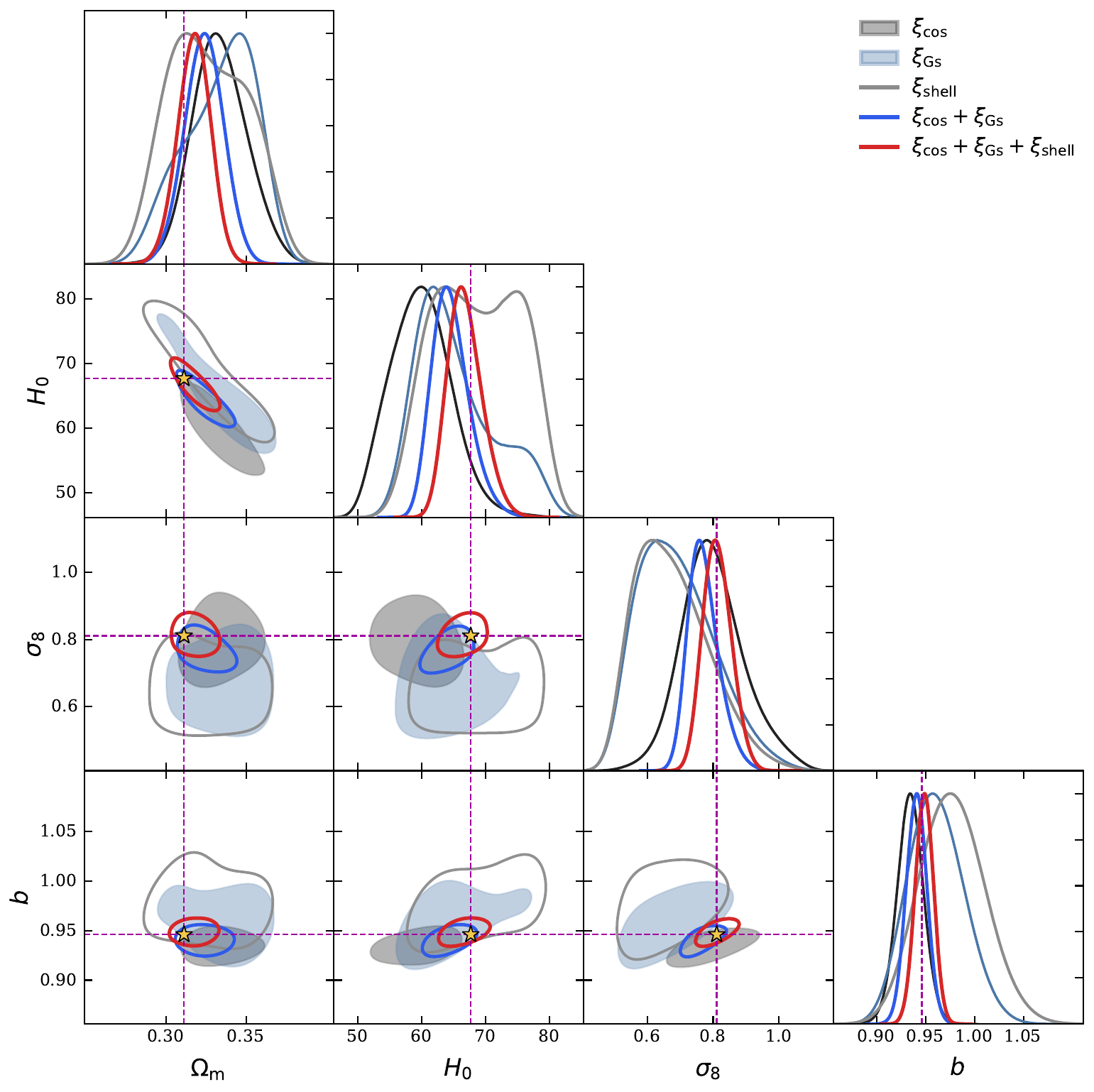}
        \par\vspace{0.3em}
        {\small (b) $h=4\,h^{-1}\,{\rm Mpc}$, 10-point, 4D constraints}
    \end{minipage}
    \caption{Marginalized four-parameter constraints on $\Omega_{\rm m}$, $H_0$, $\sigma_8$, and the effective amplitude $b$ for $h=4\,h^{-1}\,{\rm Mpc}$ over $20$--$80\,h^{-1}\,{\rm Mpc}$. Panels (a) and (b) use 7 and 10 radial sampling points, respectively. The contours compare the individual statistics $\xi_{\rm cos}$, $\xi_{\rm Gs}$, and $\xi_{\rm shell}$ with the two- and three-window combinations. Dashed lines and stars mark the fiducial cosmological parameter values. All joint constraints include the cross-covariances among windows.}
    \label{fig:h4_4d}
\end{figure*}

\begin{figure*}
    \centering
    \begin{minipage}{0.49\textwidth}
        \centering
        \includegraphics[width=\textwidth]{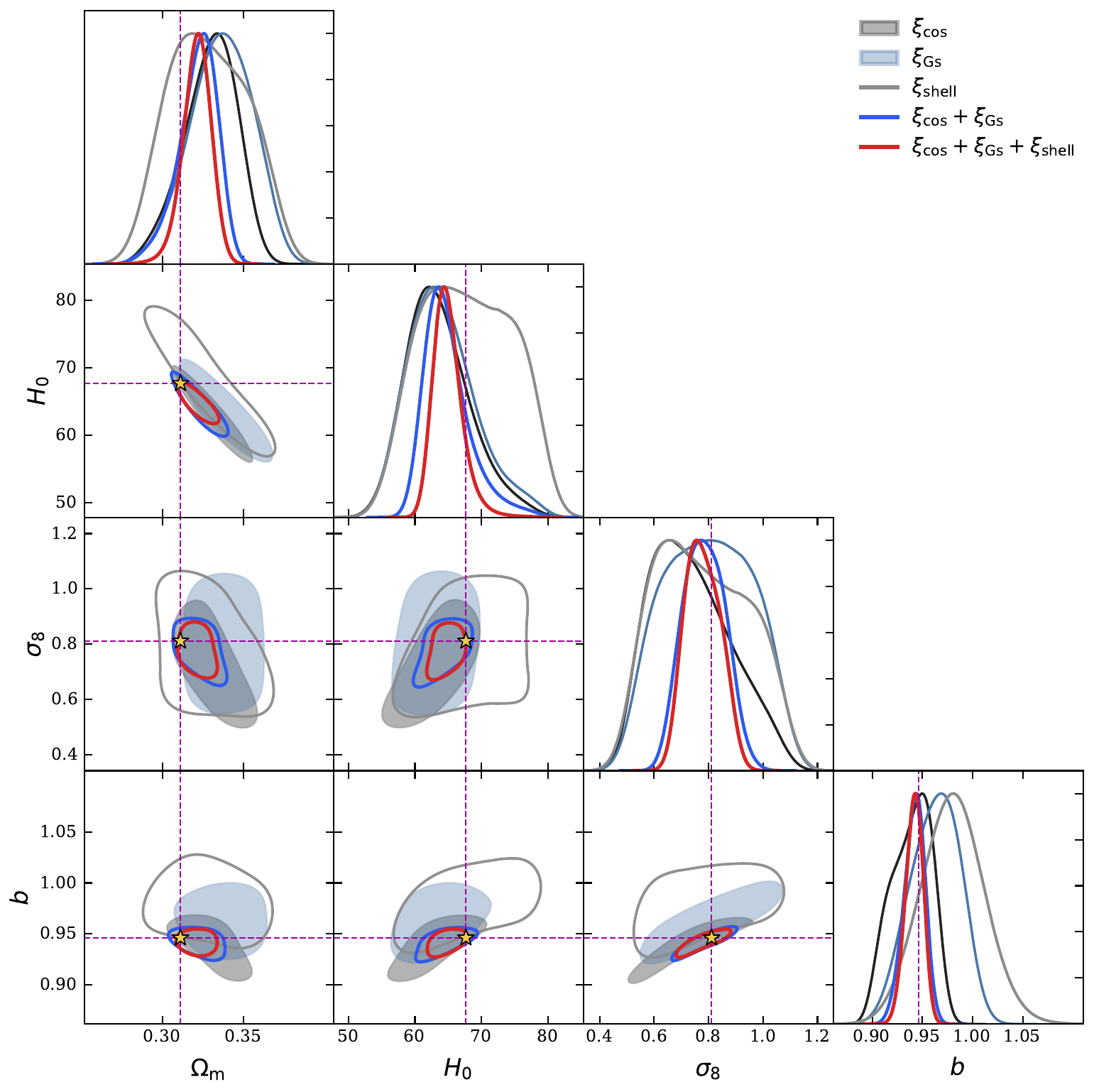}
        \par\vspace{0.3em}
        {\small (a) $h=8\,h^{-1}\,{\rm Mpc}$, 7-point, 4D constraints}
    \end{minipage}
    \hfill
    \begin{minipage}{0.49\textwidth}
        \centering
        \includegraphics[width=\textwidth]{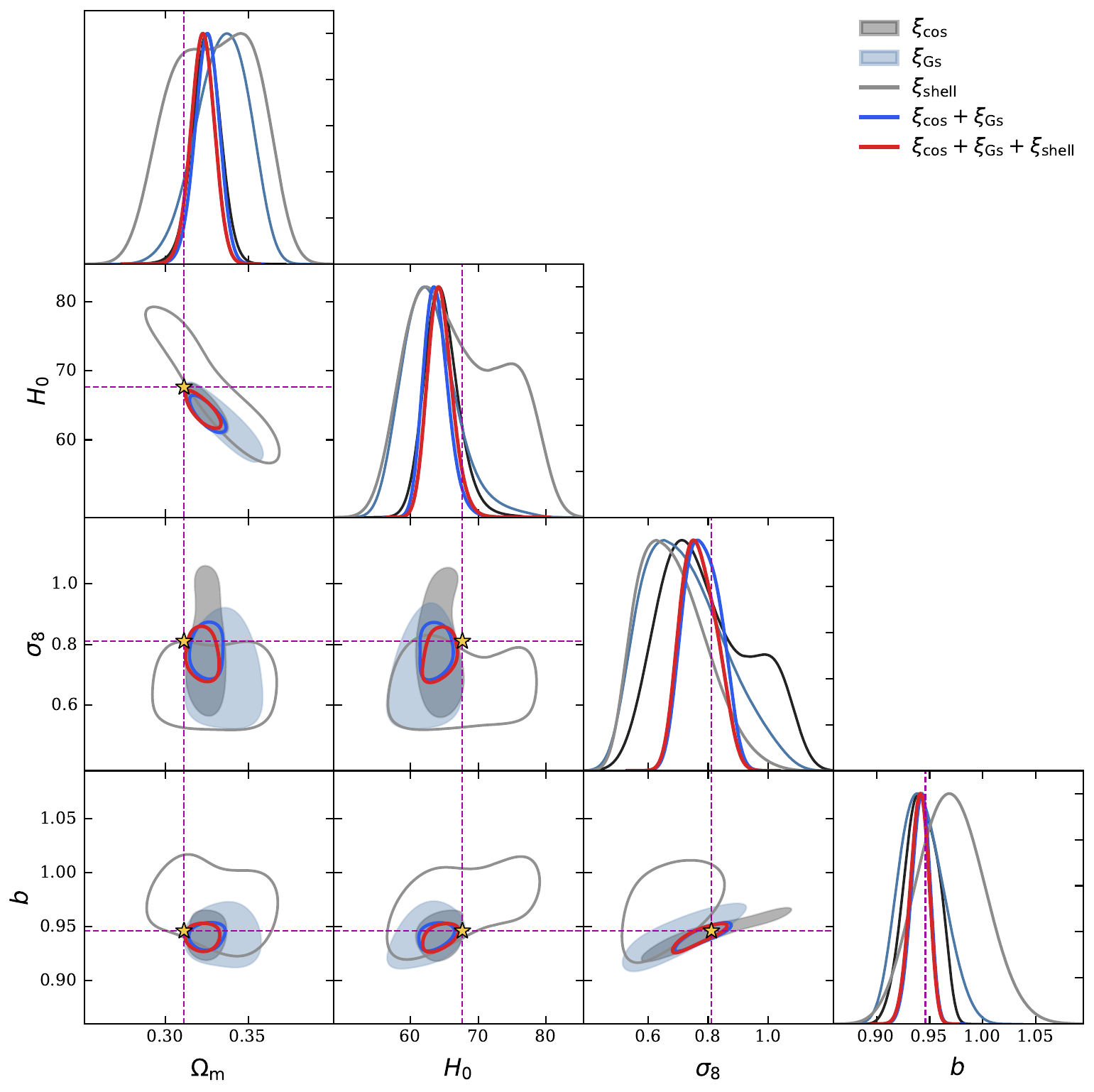}
        \par\vspace{0.3em}
        {\small (b) $h=8\,h^{-1}\,{\rm Mpc}$, 10-point, 4D constraints}
    \end{minipage}
    \caption{Marginalized four-parameter constraints on $\Omega_{\rm m}$, $H_0$, $\sigma_8$, and the effective amplitude $b$ for $h=8\,h^{-1}\,{\rm Mpc}$ over $20$--$80\,h^{-1}\,{\rm Mpc}$. Panels (a) and (b) use 7 and 10 radial sampling points, respectively. The contours compare the individual statistics $\xi_{\rm cos}$, $\xi_{\rm Gs}$, and $\xi_{\rm shell}$ with the two- and three-window combinations. Dashed lines and stars mark the fiducial cosmological parameter values. All joint constraints include the cross-covariances among windows.}
    \label{fig:h8_4d}
\end{figure*}

Figures~\ref{fig:h4_4d} and~\ref{fig:h8_4d} show the marginalized four-parameter posteriors. Allowing $H_0$ to vary generally broadens the constraints relative to the fixed-$H_0$ analysis and reveals a pronounced anticorrelation between $\Omega_{\rm m}$ and $H_0$. Because the Fourier-space kernels of the different windows assign different weights to the scale dependence of the clustering signal, combining their measurements provides complementary parameter responses and yields tighter cosmological constraints. 

The smoothing scale and radial sampling affect both the widths and central values of the four-parameter posteriors, as in the three-parameter analysis discussed in Section~\ref{subsec:discussion_smoothing}. We therefore do not discuss these effects further here. The remaining shifts in $\Omega_{\rm m}$ and $H_0$ are consistent with their degeneracy direction, with higher inferred $\Omega_{\rm m}$ accompanied by lower $H_0$. Meanwhile, $\sigma_8$ remains consistent with its fiducial value within the marginalized 68\% credible intervals across all joint-window configurations. This pattern supports our interpretation that the $\Omega_{\rm m}$--$H_0$ degeneracy plays an important role in the parameter-recovery behaviour of the four-parameter analysis.

\begin{figure*}
    \centering
    \includegraphics[width=\textwidth]{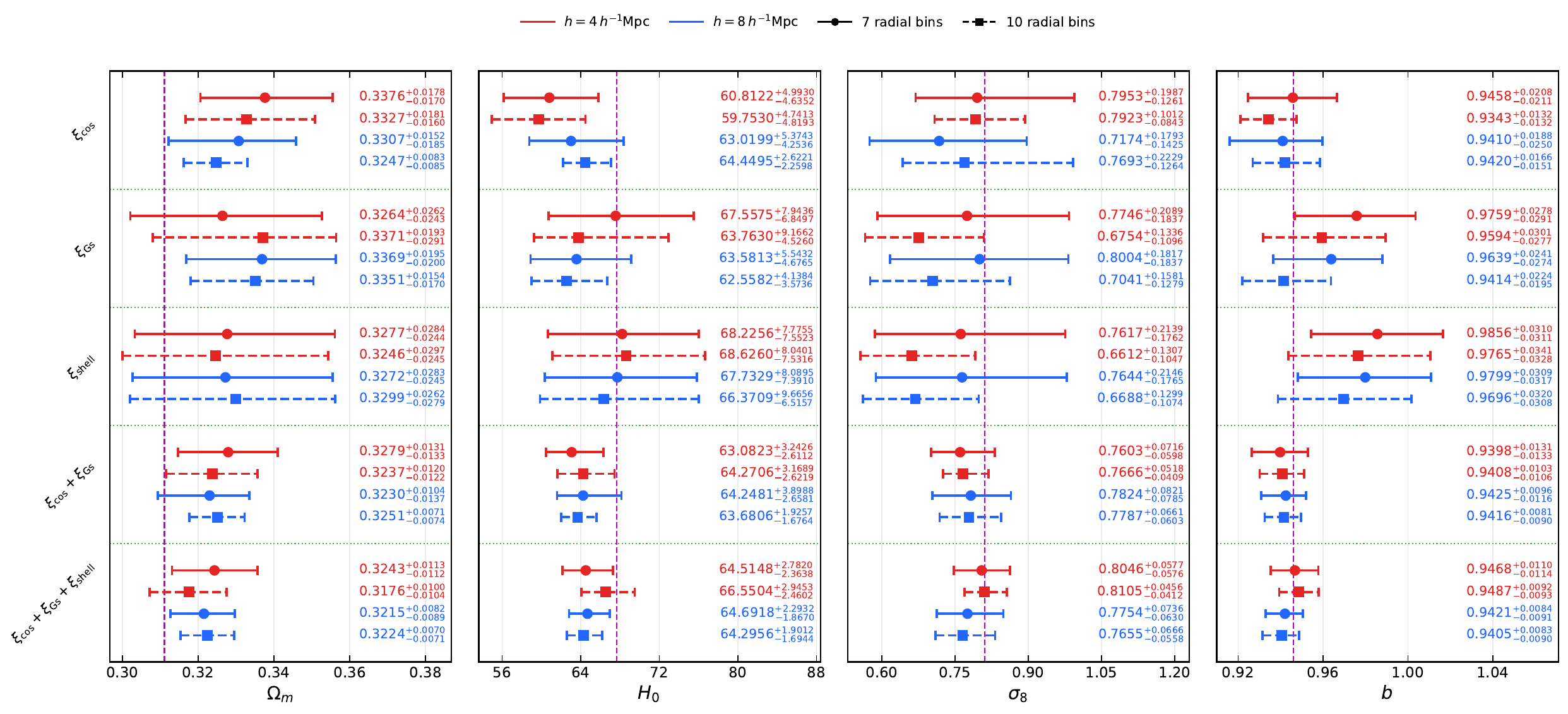}
    \caption{Marginalized four-parameter constraints for $h=4\,h^{-1}\,\mathrm{Mpc}$ (red) and $h=8\,h^{-1}\,\mathrm{Mpc}$ (blue). From left to right, the panels show $\Omega_{\rm m}$, $H_0$, $\sigma_8$, and the effective amplitude $b$ for the three individual windows and their two joint combinations. Circles with solid intervals and squares with dashed intervals denote the 7- and 10-point data vectors, respectively; the annotations give the posterior central values and asymmetric 68 per cent credible intervals. Vertical dashed lines mark the input or reference values appropriate to each configuration.}
    \label{fig:four_parameter_summary}
\end{figure*}

Figure~\ref{fig:four_parameter_summary} compares the marginalized intervals directly. Relative to the conventional $\xi_{\rm shell}$ statistic, the two-window combination $\xi_{\rm cos}+\xi_{\rm Gs}$ yields approximately $50$--$73\%$, $58$--$78\%$, and $47$--$66\%$ tighter constraints on $\Omega_{\rm m}$, $H_0$, and $\sigma_8$, respectively, across the four smoothing-scale and radial-sampling configurations. The full combination $\xi_{\rm cos}+\xi_{\rm Gs}+\xi_{\rm shell}$ yields approximately $57$--$74\%$, $65$--$78\%$, and $48$--$70\%$ tighter constraints on the same parameters, respectively. Despite this improvement, the broad individual-window contours indicate that two-point measurements from a single catalogue at $z=0.5$, restricted to $20$--$80\,h^{-1}{\rm Mpc}$, may provide limited independent information for simultaneously constraining all four fitted parameters. A natural extension is to combine measurements from multiple redshift slices and tracer samples, which may provide additional leverage through their different redshift and tracer dependences. Applying the multi-window approach to such joint measurements, with the corresponding cross-covariances and tracer-dependent modelling treated consistently, could further improve cosmological constraints and help disentangle the remaining parameter degeneracies.

\end{document}